\documentclass[a4paper,10pt,twocolumn]{article}

\usepackage[T1]{fontenc}
\usepackage[hmargin=17mm,vmargin=18mm,footskip=10mm]{geometry}
\usepackage{amsmath,amssymb}
\usepackage{newtxtext,newtxmath}
\usepackage{microtype,graphicx,booktabs,tabularx}
\usepackage{xcolor,caption}
\usepackage{stfloats,flushend}
\renewcommand{\baselinestretch}{1.01}
\usepackage{needspace}
\usepackage{hyperref}
\definecolor{link}{HTML}{075876}
\hypersetup{colorlinks=true,linkcolor=link,citecolor=link,urlcolor=link,
 pdftitle={The Value and Limits of Application-Aware Planning for Hybrid Quantum Execution},
 pdfauthor={Markiian Tsymbalista and Ihor Katernyak},
 pdfsubject={Quantum computing, execution planning and resource allocation},
 bookmarksnumbered=true}
\newcolumntype{Y}{>{\raggedright\arraybackslash}X}
\newcommand{\headingface}{\normalfont\fontfamily{lmr}\mdseries\selectfont\color{black}}
\makeatletter
\renewcommand{\section}{\@startsection{section}{1}{0pt}%
 {-13pt plus -2pt minus -2pt}{7pt plus 1pt}%
 {\centering\headingface\large\scshape}}
\renewcommand{\subsection}{\@startsection{subsection}{2}{0pt}%
 {-11pt plus -2pt minus -1pt}{5pt plus 1pt}%
 {\raggedright\headingface\fontsize{11}{13}\selectfont}}
\renewcommand{\paragraph}{\@startsection{paragraph}{4}{0pt}%
 {-5pt plus -1pt minus -1pt}{-.6em}{\headingface\itshape}}
\renewcommand{\@seccntformat}[1]{\csname the#1\endcsname.\hspace{.55em}}
\makeatother
\DeclareCaptionFont{labelroman}{\headingface\itshape}
\renewcommand{\arraystretch}{1.13}
\renewcommand{\dblfloatpagefraction}{.94}
\renewenvironment{abstract}{%
  \small\begin{list}{}{\setlength{\leftmargin}{9mm}\setlength{\rightmargin}{9mm}}%
  \item\relax{\headingface\itshape Abstract.}\enspace\ignorespaces
}{\end{list}}
\begin{document}
\twocolumn[{%
\begin{center}
{\headingface\fontsize{18}{21}\selectfont
The Value and Limits of Application-Aware\\
Planning for Hybrid Quantum Execution\par}
\vspace{10pt}
{\headingface\large Markiian Tsymbalista\textsuperscript{1*} and Ihor Katernyak\textsuperscript{1}\par}
\vspace{3pt}
{\headingface\small \textsuperscript{1}Ivan Franko National University of Lviv, Lviv, Ukraine\par}
\vspace{2pt}
{\headingface\footnotesize \textsuperscript{*}\textit{Corresponding author} \enspace\href{mailto:markiian.tsymbalista@lnu.edu.ua}{markiian.tsymbalista@lnu.edu.ua}
\qquad \textit{Contributing author} \enspace\href{mailto:ihor.katernyak@lnu.edu.ua}{ihor.katernyak@lnu.edu.ua}\par}
\end{center}

\begin{abstract}
How much of a hybrid quantum planner's accuracy comes from choosing an execution mode, and how much from ranking plans within it? We exchanged these decisions in both orders on 144 simulated workloads with direct execution, circuit cutting and entanglement-assisted gates. The contribution attributed to mode choice depended on whether mode selection or within-mode ranking was changed first. Reranking only entanglement-assisted plans in a calibrated physical heuristic recovered 91.32\% of a global random forest's advantage without changing any mode choice. We fixed this post hoc revision before simulating 320 new workloads. On 128 XXZ chains, global ranking reduced mean normalized error by 27.5\% and 29.7\% relative to the initial heuristic at two budgets. Keeping the initial mode choices, the revised heuristic reduced error by 23.6\% and 22.2\% relative to global ranking. Across budgets, the revised heuristic achieved lower mean error on depth-two MaxCut, while global ranking performed better at both Ising depths. The planned pooled comparison was not possible because no new depth-one MaxCut graph met the eligibility criteria. On ten Ising workloads executed on IBM Kingston, global ranking reduced mean error relative to both local controls, but joint statistical superiority was not established. Two simulated risk-aware planning studies (512 and 384 workloads) ruled out the targeted 10\% reduction in mean loss among the worst 5\% of returns relative to mean-only selection. In a service model with persistent link scarcity, flexible retry limits and actual-use accounting reduced mean loss by 56.35\% relative to charging the full reservation at a fixed cap of four. Expected link attempts rose by 92.66\%. With the revised rules, exact dynamic programming added little over the best tested conventional controller.
\end{abstract}
\vspace{3pt}
}]

\section{Introduction}\label{sec:intro}

For a MaxCut circuit at fixed angles, the user wants one number, the expected cut size. Two planners can both decide to cut the circuit yet place the cuts differently and allocate measurements to different terms. One reconstruction may be more accurate even when the intact circuit would outperform both. How much of a reported gain comes from choosing a better reconstruction, and how much from deciding whether to cut?

Scaling beyond a single quantum processing unit (QPU) makes this distinction consequential. Adding physical qubits complicates connectivity, control, calibration and noise management. For applications that require an expectation value, three families of plans can meet the same request under different hardware constraints. Direct execution (DIRECT) runs the intact circuit on one QPU when it fits. Circuit cutting (CUT) runs smaller circuits on one or more QPUs and combines the measurements classically. Entanglement-assisted execution (REMOTE) uses shared entangled pairs to implement gates between modules. Our REMOTE results depend on a model of the link.

Capacity determines which alternatives are feasible. Compilation, qubit placement and measurement allocation can then change the accuracy and cost of individual plans within each mode. We compare plans for the same observable under a common execution budget. Our menus exclude plans that combine CUT and REMOTE. A reduction in observable error alone establishes neither higher state fidelity, greater circuit capacity nor quantum advantage.

We use two additional studies to examine decisions that mean accuracy on a single request leaves open. A scheduler may need to protect users from unusually large errors. In a sequence of requests it may also need to conserve link capacity for later arrivals.

\textbf{RQ1} asks how much of a gain on a fixed menu comes from mode choice and how much from ranking plans within a mode. We exchange these decisions in both orders. On the same 128 simulated XXZ chains, changing only how a calibrated physical heuristic ranked REMOTE plans reversed its comparison with a global random forest at both budgets.

\textbf{RQ2} asks whether a penalty for predicted excess loss protects the worst 5\% of complete estimates. Two tests excluded the target reduction of 10\% relative to mean-only selection, leaving smaller effects uncertain. \textbf{RQ3} asks how much sequential performance depends on planning, retry limits and resource accounting. In a model with scarce links, changing the service rules mattered more than further optimizing the planner and increased link use. Each study has its own workloads and controls.

\subsection{Relation to earlier work}

Application benchmarks compare workflows, and compilation tools can select devices and passes \cite{quark,mqt}. Quetschlich et al.\ use the divergence between target and generated distributions to guide compilation for a quantum generative model \cite{applicationaware}. Hartnett et al.\ learn to rank layouts of the same circuit using Hellinger fidelities measured on hardware \cite{hartnett2024layouts}. These studies establish precedents for both application-specific objectives and ranking equivalent implementations.

Howe et al.\ compare expectation errors and output fidelity for intact circuits and two partitioning methods \cite{howe2026partition}. Eslaminia and Le Beux optimize cut count and maximum routed subcircuit depth, then validate the reconstructed expectation by its relative error at fixed shots \cite{eslaminia}. A separate scheduler by Howe et al.\ scores intact execution, sequential and distributed cutting, and deferral using queueing, execution, communication and reconstruction costs and a fidelity proxy \cite{howe}. Distributed cutting in that comparison assigns fragments to processors. Our REMOTE plans instead consume shared pairs for gates between modules. Gupta et al.\ compare noisy remote gates and cutting for GHZ preparation \cite{gupta}.

Here the global rule predicts the normalized absolute error of a complete estimate before seeing the current outcomes. On the same feasible menu we exchange mode choice and within-mode ranking in both orders. This comparison measures how the gain assigned to each decision depends on the other decision held fixed.

Signed decompositions define estimators for cut circuits \cite{cutqc,mitarai,schmitt}. Distributed compilation can reduce the number of shared pairs needed for groups of operations \cite{autocomm,wuentanglement}. Network experiments demonstrate entanglement delivery and optical interprocessor gates \cite{pompili,mainoptical}. QNodeOS and Qoala address network execution and classical--quantum dependencies \cite{qnodeos,qoala}. Resource-aware systems address utilization, latency, error and reconstruction cost \cite{qonductor,qos,qtpu}. Recent work jointly considers partitioning and entanglement, link contention or online placement \cite{eclipse,interq,osdqc}. Our menus separate signed cutting from interprocessor assistance. We study the consequences of committing to a physical recipe and decoder under an explicit budget.

Measurement and execution can also respond to intermediate data. AEQuO selects Pauli measurements, ShotQC allocates fragment measurements, IncrementalExecution monitors distribution stability and MAESTROCUT adapts partitioning and shot allocation \cite{aequo,shotqc,incremental,maestro}. Here the single-request selectors commit before current outcomes are observed. In a separate feedback comparison, a retry decision can change both the number of successful scores and the balance available for later trials.

Our earlier work describes quantum runtime interfaces \cite{runtimeblueprint}. Here we evaluate the error of a complete observable estimate. We draw on decision-focused prediction \cite{spo}, link policies \cite{dahlberg,kht,tranpacket} and stochastic resource allocation \cite{knapsack,kang} to compare paired plans, policy-specific loss distributions and successive uses of a shared link.

\section{Comparing complete execution~plans}\label{sec:model}

\subsection{Requests, budgets and error}

A workload (root) $r$ specifies a circuit $U_r$ on $n_r$ qubits, including state preparation, and an observable $O_r$. The requested expectation is $\mu_r^\star=\langle 0^{n_r}|U_r^\dagger O_rU_r|0^{n_r}\rangle$. A request $x=(r,c,P,k)$ fixes the workload, device context $c$, execution budget $P$ and recipe realization $k$. A physical plan specifies the placement, compiled operations, measurement settings, integer allocations, reservations and decoder. The feasible menu $\mathcal A(x)$ contains plans that fit the available hardware and supply every required setting (Table~\ref{tab:contracts}).

One \emph{device participation} is one QPU taking part in one execution trial. An intact run or a fragment run counts once. A joint REMOTE trial counts twice, even if link generation stops early. Equal $P$ allows different numbers of usable measurements, native CX gates and link attempts, as well as different durations and costs.

\begin{table*}[!tbp]
\caption{Physical plans for one estimate of the same observable. The budget $P$ counts device participations. A trial can consume its allocation without yielding a usable outcome. A link hold reserves capacity for REMOTE.}
\label{tab:contracts}
\centering\small\setlength{\tabcolsep}{6pt}
\begin{tabularx}{\linewidth}{@{}lYY@{}}\toprule
Mode & Feasibility and consumption & Complete return\\\midrule
DIRECT & The intact circuit fits a legal device. Allocate $P$ trials across bases. & Combine measurement-group means with observable coefficients.\\
CUT & Fragment settings fit with required flags and integer allocations totaling $P$. & Combine signed terms or independent fragment products. Reuse of records induces covariance.\\
REMOTE & Modules, ports, communication qubits and the link hold fit. A joint trial uses two participations. & Apply corrections and decode complete survivors in every required group over $P/2$ trials.\\\bottomrule
\end{tabularx}
\end{table*}

Let $\widetilde\mu$ be the estimate reconstructed from all settings. Projection $\Pi_{\mathcal B_r}$ clips it to a known physical interval $\mathcal B_r$. With scale $s_r>0$, the loss $L$ of a complete request is
\begin{equation}\label{eq:loss}
 L=\begin{cases}
 |\Pi_{\mathcal B_r}(\widetilde\mu)-\mu_r^\star|/s_r,&\text{\shortstack[l]{if the decoder returns\\a complete estimate,}}\\
 1,&\text{if the estimate fails}.
 \end{cases}
\end{equation}
A missing group can cause failure despite survivors elsewhere. Every primary comparison has legal choices. When data acquisition is interrupted and paired outcomes are unavailable, the corresponding comparison cannot be evaluated.

For MaxCut, $\mathcal B_r=[0,|E_r|]$ and $s_r=|E_r|$ for edge set $E_r$. For spin energies, $\mathcal B_r=[-\Lambda_r,\Lambda_r]$ and $s_r=2\Lambda_r$, where $\Lambda_r$ sums the absolute Pauli coefficients. Multiplication by $s_r$ restores native units. Energy per site additionally divides by the number of spins. Section~\ref{app:contexts} specifies the circuits and physical assumptions.

\subsection{What a paired comparison identifies}

Consider two schedulers serving the same request $x$, with its workload, hardware, budget and recipe fixed. One may have access to a better plan, or it may choose more accurately among the plans available to both. To distinguish these effects, let $M$ be a nonempty set of feasible plans drawn from $\mathcal A(x)$ and let $a$ be one plan in $M$. Its expected loss
\[
 R_x(a)=\mathbb E[L\mid x,a]
\]
averages the loss $L$ (normalized error or unit failure penalty) in Eq.~\eqref{eq:loss} over repetitions of the entire execution, including noise, measurement outcomes and any failed attempts. The lowest expected loss attainable on this menu is $R_x^*(M)=\min_{a\in M}R_x(a)$.

A selection rule $\pi$ chooses the plan $\pi(x)\in M$ before execution. Its \emph{selection regret} is the excess expected loss $g_x(\pi,M)=R_x(\pi(x))-R_x^*(M)$. For $i=0,1$, let $\pi_i$ use menu $M_i$. If a shared plan has the same execution law in both menus, the expected gain from replacing rule 0 with rule 1 is
\begin{equation}\label{eq:attribution}
\begin{aligned}
 &R_x(\pi_0(x))-R_x(\pi_1(x))\\
 &\quad=\underbrace{R_x^*(M_0)-R_x^*(M_1)}_{\text{change in attainable loss}}\\
 &\qquad+\underbrace{g_x(\pi_0,M_0)-g_x(\pi_1,M_1)}_{\text{change in selection regret}} .
\end{aligned}
\end{equation}
Adding and subtracting the two minima gives this identity. A positive difference favors the second rule. With a common menu the minima cancel, so paired returns estimate the change in selection regret even if we never execute the best plan. Removing a mode can change both terms. The observed gain alone then cannot tell us which selector made better use of its menu.

\begin{figure*}[!tbp]
\centering\includegraphics[width=1\linewidth]{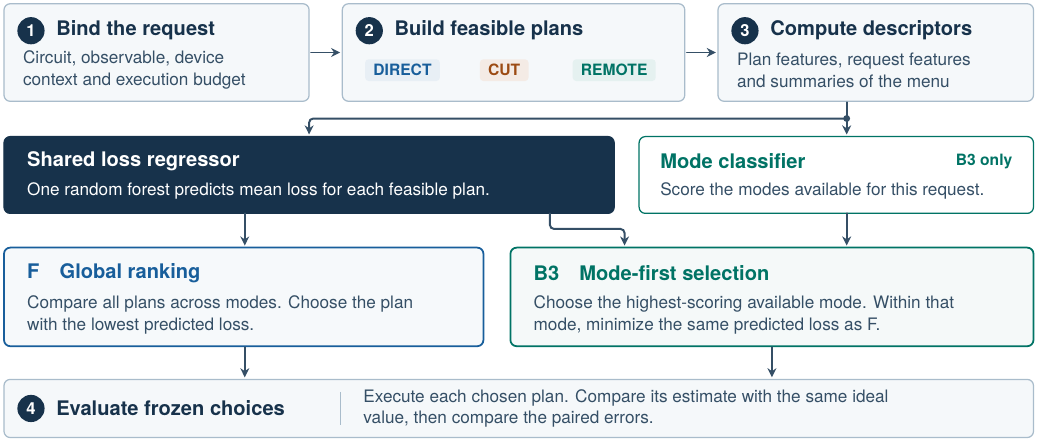}
\caption{How does a separate mode decision change selection? Both rules use the same feasible menu and the same fitted loss regressor. $F$ compares all plans. B3 first restricts the choice to the mode selected by its classifier. Test-set ideal values and execution outcomes enter only after the choices are fixed.}
\label{fig:pipeline}
\end{figure*}

\subsection{Fitted selectors and controlled substitutions}

Can choosing a mode first help when both selectors use the same plan scores? Figure~\ref{fig:pipeline} shows the shared prediction step and the two ways of using it. The global selector $F$ minimizes predicted loss across all feasible plans. The mode-first selector B3 uses a classifier with 200 state and menu descriptors to choose an available mode, then minimizes the same loss prediction within that mode. Its training labels compare the regressor's mode representatives on separate replicates. A difference in their selected plans therefore traces to mode choice.

The shared random forest \cite{randomforest} has 192 trees. Its 272 descriptors cover circuit interactions and angles, the observable, noise and connectivity, allocations, native work, cut coefficients, expected waits, a physical proxy and 92 menu summaries. Identifiers, ideal values and outcomes are excluded. Fourfold validation on 24 training roots kept all states of each root together and selected a minimum leaf size of two. Targets average four finite returns per plan. Separate replicates score choices on validation roots. Eight other development roots had been exposed before evaluation.

The physical score $S$ combines bias, sampling and failure terms. Our initial calibrated physical heuristic $H$ minimizes a pooled ridge prediction on 50 standardized coordinates, including a transformation of $S$. Grouped training selected penalty .01. Both $H$ and $F$ resolve exact ties by smallest plan identifier. Comparing them changes both the features and the model class (Section~\ref{app:ranking}).

To separate the decisions, let $W$ take the mode of $H$ and the ranking of $F$. Conversely, $Y$ takes the mode of $F$ and the ranking of $H$. We compute scores on the full menu before restricting the choice. Writing $R(H)$ for $R_x(H(x))$ and similarly for the other rules, we obtain
\begin{equation}\label{eq:withinmode}
\begin{aligned}
 &R(H)-R(F)\\
 &\quad=\underbrace{R(H)-R(W)}_{\Delta_{\rm within}}+
        \underbrace{R(W)-R(F)}_{\Delta_{\rm mode}}\\
 &\quad=\underbrace{R(H)-R(Y)}_{\text{mode first}}+
        \underbrace{R(Y)-R(F)}_{\text{ranking second}} .
\end{aligned}
\end{equation}
If the rules choose the same mode, $W=F$. Otherwise the contribution of each step can depend on which decision changes first.

Inspection of MAIN-144 motivated one further control, $H^\prime$. It retains the mode of $H$ and its exact DIRECT and CUT plans. Within REMOTE it minimizes $S$, breaking ties by modeled time and then identifier. The corresponding intermediate plan $Y^\prime$ applies this revised ranking in the mode chosen by $F$.

\begin{table}[!htbp]
\centering\small
\caption{One request, one feasible menu $M$. Compute scores and mode probabilities $p_j$ once. A plan $a$ has mode $m(a)$, and $M_j$ contains the plans in mode $j$. The last row exchanges one decision at a time. B3 alone uses the classifier.}
\label{tab:rule}
\begin{tabularx}{\linewidth}{@{}lY@{}}\toprule
Step & Operation \\\midrule
Score & For $U\in\{H,F,S\}$, let $a_U(A)$ minimize its full-menu score over $a\in A$.\\
Global & $H\gets a_H(M)$, $F\gets a_F(M)$, $S\gets a_S(M)$.\\
Within & $h(j)\gets a_H(M_j)$, $f(j)\gets a_F(M_j)$ for every available mode.\\
Revise & $h'(j)\gets a_S(M_j)$ for REMOTE, otherwise $h(j)$. Set $H^\prime\gets h'(m(H))$.\\
Classify & $j^*\gets\arg\max_{j:M_j\ne\varnothing}p_j$. Set $\mathrm{B3}\gets f(j^*)$.\\
Exchange & $W\gets f(m(H))$, $Y\gets h(m(F))$, $Y^\prime\gets h'(m(F))$.\\\bottomrule
\end{tabularx}
\end{table}

Table~\ref{tab:rule} specifies the substitutions. Even when $H$ chooses CUT, $Y^\prime$ uses $S$ if $F$ chooses REMOTE. Exact classifier ties favor DIRECT, then CUT, then REMOTE. Identical plans share the same joint records. Neither substitution path invokes the B3 classifier.

\Needspace{9\baselineskip}
\section{RQ1. Which planning decisions improve the estimate?}\label{sec:main}

\subsection{The original simulation design}

How much does global ranking improve on a calibrated physical heuristic when both can execute the same plans? The MAIN-144 simulation panel crossed two families with two circuit depths (Table~\ref{tab:evidence}). We used the quantum approximate optimization algorithm for MaxCut \cite{farhi} and a Hamiltonian variational ansatz for transverse-field Ising energy \cite{wiersema}, both at fixed angles. Each stratum had 36 eight-qubit workloads. We distinguished graphs up to isomorphism and Hamiltonians up to reflection. Only depth-one MaxCut required a balanced partition with exactly two disjoint crossing edges. Comparisons across depths therefore change the graph population and the available recipes.

\begin{table*}[!tbp]
\caption{Units of evidence. Each root is a distinct workload. Settings, recipes and repeated measurements contribute to each workload's estimate. They do not increase the number of independent workloads.}
\label{tab:evidence}\centering\small\setlength{\tabcolsep}{6pt}
\begin{tabularx}{\linewidth}{@{}p{.215\linewidth}p{.35\linewidth}Y@{}}\toprule
Comparison & Workloads and resources & Inference or scope\\\midrule
MAIN-144 simulation & 144 roots, four profiles, two budgets and two recipe realizations & Paired gains by root, stratified by family and depth. All legal plans evaluated.\\
XXZ-96 transfer & 96 spin chains at the lower budget, four profiles & Paired gains by root within depth. Selected plans evaluated.\\
New MaxCut and Ising & 64 roots per available stratum, both budgets & Separate descriptive intervals for three strata. No eligible depth-one MaxCut draw.\\
XXZ-128 transfer & 128 roots, both budgets & Eight simultaneous contrasts with equal depth weights.\\
IBM Kingston & 10 Ising Hamiltonians, 16,384 shots per plan & One measured return per selected plan and Hamiltonian.\\
Calibration model (E1) & 66 other Hamiltonians, 16,384 modeled shots per plan & Expected-loss bounds on a fixed panel with a specialized DIRECT plan.\\
Tail-risk tests & 512 and 384 held-out roots, eight returns per state & Each policy's own tail. Resampling keeps whole roots together.\\
Sequential service & 12 fixed graphs, 24 requests, 1,024 participations each & Paired episodes or integrated expectations conditional on the catalog.\\
Within-request control & Same graphs, 512 mandatory REMOTE trials in the terminal comparison & Conditional policy values, numerical integration error and optimization bounds.\\\bottomrule
\end{tabularx}
\end{table*}

Four profiles, two budgets ($P=16{,}384$ and $262{,}144$) and two recipe realizations gave 2,304 states with 14--19 legal plans each. We fixed menus and decisions before scoring the 35,888 state--plan pairs, each with four complete returns. Identical choices shared the same returns. We applied Eq.~\eqref{eq:loss} before averaging within states, roots and equally weighted strata.

The internal protocol specified four gains and four gains above practical margins. For the physical controls these margins were .025 edge or .0025 energy per site. For the two-mode controls they were .010 edge or .0010 energy per site. We normalized each margin by workload. We used 50,000 stratified paired bootstrap samples of whole roots \cite{efron}, with Bonferroni tails of $.05/16$ for approximate simultaneous 95\% coverage of the eight endpoints. All intervals condition on the fitted models.

The primary comparisons measure the gain from replacing a complete selection rule. To learn which decision produced the gain, we next hold one decision fixed at a time. We chose these substitutions after inspecting MAIN-144, so their intervals omit uncertainty from selecting the comparisons \cite{trainselection}.

\subsection{How much of the gain survives a change in the reference ranking?}

\begin{figure}[!htbp]
\centering
\includegraphics[width=\linewidth]{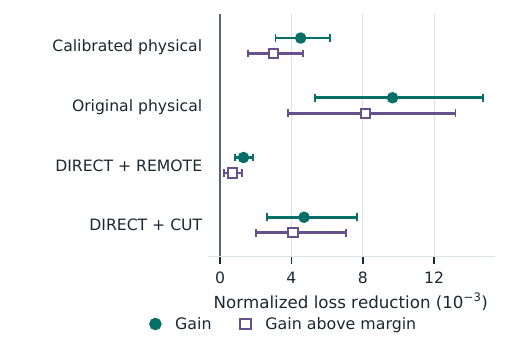}
\caption{Does $F$ beat each control by a useful amount? Filled markers show the reduction in normalized loss on 144 MAIN workloads. Open markers subtract each root's practical margin before averaging. Positive values favor $F$. Intervals cover the eight original endpoints jointly at approximately 95\%. The two-mode controls were refitted.}
\label{fig:main}
\end{figure}

Global ranking reduced mean normalized loss on MAIN-144 by 30.29\% relative to $H$, from .014933 to .010410. All four lower limits remained positive after subtracting the practical margins (Figure~\ref{fig:main}, open markers). Did the forest choose better modes? Two CUT plans can use different cuts and shot allocations, so even a large gain can arise without a single change of mode.

\begin{table*}[!tbp]
\caption{MAIN-144. For each control, the gain is its mean loss minus the mean loss of $F$. The lower block changes ranking first in Eq.~\eqref{eq:withinmode}. Intervals have approximate simultaneous 95\% coverage within the original eight-endpoint family (upper block) and a separate retrospective three-contrast family (lower block).}
\label{tab:main}
\centering\small\setlength{\tabcolsep}{6pt}
\begin{tabular*}{.94\linewidth}{@{\extracolsep{\fill}}lrrr@{}}\toprule
Control or paired contrast & Mean loss & Gain ($10^{-3}$) & Interval ($10^{-3}$)\\\midrule
Calibrated physics $H$ & .014933 & 4.523 & $[3.114,6.175]$\\
Original physics $S$ & .020081 & 9.670 & $[5.340,14.730]$\\
Refitted DIRECT + REMOTE & .011728 & 1.317 & $[.855,1.826]$\\
Refitted DIRECT + CUT & .015121 & 4.711 & $[2.636,7.676]$\\\midrule
Ranking within the initial mode ($H-W$) & & 4.145 & $[3.131,5.371]$\\
Subsequent mode change ($W-F$) & & .378 & $[-.014,.806]$\\
Within minus mode & & 3.766 & $[2.848,4.927]$\\\bottomrule
\end{tabular*}
\end{table*}

\begin{figure*}[!tbp]
\centering
\includegraphics[width=.985\linewidth]{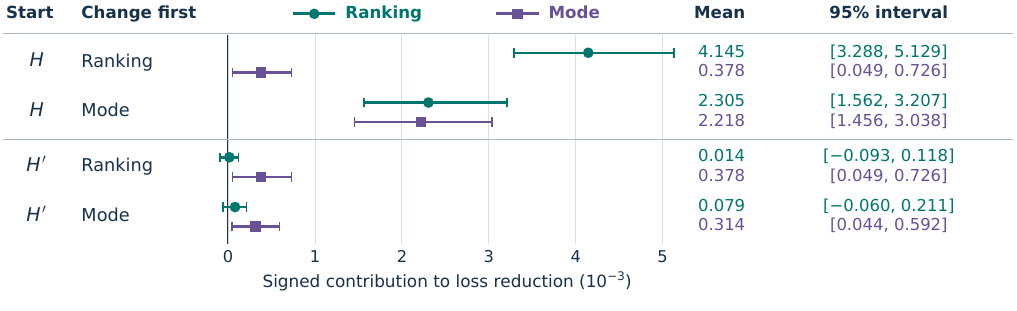}
\caption{Two retrospective paths to $F$ on 144 MAIN workloads. For each starting rule ($H$ or $H^\prime$), ranking first passes through $W$. Mode first passes through $Y$ or $Y^\prime$, using the mode of $F$. The intermediate plan changes each share. Positive contributions reduce loss. Pointwise 95\% paired bootstrap intervals here differ from the simultaneous intervals in Table~\ref{tab:main}.}
\label{fig:paths}
\end{figure*}

To locate the gain, Figure~\ref{fig:paths} traces two paths between the same endpoints. On $H\to W\to F$ we first let the forest rank plans inside the mode chosen by $H$, then let it choose the mode. The first step supplied .004145 of the .004523 gain, or 91.63\%. On $H\to Y\to F$ we first imposed the mode of $F$ while keeping the ranking of $H$. Reranking within that mode then supplied .002305, or 50.96\%. These shares depend on the intermediate plan and cannot serve as universal weights.

The remaining mode contribution $W-F$ was .000378. Its pointwise 95\% interval in Figure~\ref{fig:paths} excludes zero. The wider simultaneous interval in Table~\ref{tab:main} includes zero. The evidence for a positive contribution thus depends on which comparisons the interval must cover.

Where could the physical heuristic be improved? The 1,104 states in which $H$ chose REMOTE accounted for 97.02\% of the signed $H-F$ difference. We replaced the ridge ranking only there with the physical score $S$. This changed 1,101 plans while preserving every mode choice. The resulting $H^\prime$ recovered .004130, or 91.32\% of the original gain, without refitting $H$. This retrospective comparison measures what a change to the heuristic alone could recover.

Starting from $H^\prime$, the ranking-first path still passes through $W$ because the initial mode is unchanged. Ranking now contributes only .000014. The mode-first path instead passes through $Y^\prime$, assigning .000314 to mode and .000079 to ranking. The mode in $Y$ and $Y^\prime$ comes from $F$ throughout. Averaging over orders, ranking minus mode was .001927 for $H$ and $-.000299$ for $H^\prime$. The latter pointwise interval $[-.000620,.000005]$ leaves their ordering uncertain (Section~\ref{app:paths}).

\paragraph{Residual gain and budget.}
The remaining gain of $F$ was .000393, or 3.63\% of the loss of $H^\prime$, below the mean original margin .001528. Its simultaneous interval barely excludes zero in a retrospective family of four contrasts and includes zero in a family of nine (Section~\ref{app:remote}). Across budgets the gain increased by .000762, with a nominal 95\% interval $[.000384,.001173]$. The same data motivated the revision and the budget comparison. Testing the revised heuristic on unseen workloads remained essential.

\paragraph{Forecasts on selected plans.}
Can the forest also predict how much a user will gain? We subtracted its predicted loss for $F$ from its prediction for the control's plan, counting shared choices as zeros. Against $H$ the mean forecast was .006201 versus .004523 in simulation (bias .001678). Against $H^\prime$ the forecast was .001932 versus .000393. The overestimate of .001539 exceeded the gain itself. The predicted advantage is nonnegative by construction because $F$ minimizes that forecast. Correctly ordering plans need not give a calibrated estimate of the improvement.

\paragraph{Changing the feasible set.}
Adding REMOTE to DIRECT and CUT can lower the best attainable loss while increasing selection regret (Eq.~\eqref{eq:attribution}). The comparison with a refitted two-mode selector combines these effects. With full-menu descriptors retained, the mean gain was .16087 edge for MaxCut and $-.00256$ total energy units for Ising. When DIRECT could also use a full-width module, the REMOTE increment was negative at both budgets. The profiles vary connectivity, calibration and link conditions together, so these differences cannot isolate a link effect.

\subsection{Does global ranking outperform mode-first selection on a new workload family?}\label{sec:xxz}

On MAIN-144, B3 and $F$ chose the same plan in 2,016 of 2,304 states. The descriptive gain of $F$ over B3 was just .00000691. Their common regressor lets us test an alternative to global ranking while holding the within-mode ranking fixed. We therefore made B3 a primary control alongside $H$ in the first transfer test.

\begin{figure}[!htbp]
\centering\includegraphics[width=\linewidth]{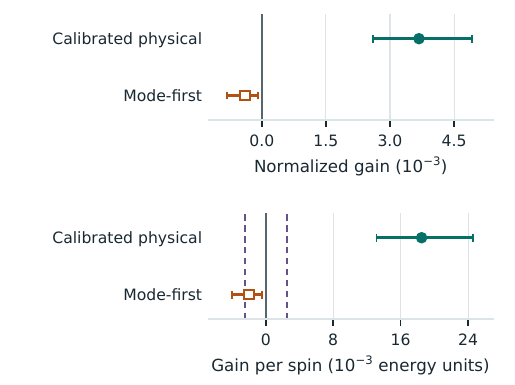}
\caption{XXZ-96. Control minus $F$ in normalized loss (top) and energy per spin (bottom). Positive values favor $F$. Dashed lines mark the practical threshold for $F$ ($+0.0025$) and its mirror for B3 ($-0.0025$). Each interval has nominal 98.75\% coverage in a family of four. The B3 interval per spin crosses the negative threshold but excludes zero.}
\label{fig:xxz}
\end{figure}

We kept the trained models fixed and evaluated 96 disordered XXZ chains, 48 at each depth. Four profiles and two recipe realizations at $P=16{,}384$ gave 768 states on these 96 independent workloads. Exchange interactions precluded the joint two-rotation cut. We evaluated the union of six policies' selected plans. Figure~\ref{fig:xxz} asks whether a gain in normalized loss also clears a practical threshold in energy per spin.

Relative to $H$, $F$ reduced mean normalized loss by 27.1\%. Relative to B3, its loss was 4.15\% higher, using the B3 mean as denominator. The paired contrasts $H-F$ and $\mathrm{B3}-F$ were $.003678$ $[.002600,.004915]$ and $-.000394$ $[-.000822,-.000086]$. In energy per spin, $H-F$ was $.018486$ $[.013139,.024622]$. B3 improved on $F$ by .001968 per spin. The signed interval for $\mathrm{B3}-F$, $[-.004026,-.000436]$, excludes zero but spans $-.0025$. It supports the direction of the gain while leaving its practical size uncertain.

The transfer criterion required positive normalized lower limits for $F$ against both controls, a per-spin lower limit above .0025 against at least one, and robustness of the corresponding point comparisons to deleting any one or two chains (Section~\ref{app:stat}). The comparison with B3 violated the first condition. All 96 disagreements occurred on 40 depth-one chains, where $F$ chose REMOTE and B3 chose CUT. The rules chose identical plans in all 384 depth-two states.

Could $H^\prime$ have changed the conclusion here too? Reconstructing the menus recovered its plan identifiers, but 250 states on 56 chains lacked the corresponding measurements. An identifier cannot supply an execution outcome. A comparison covering the entire panel therefore required new data.

\begin{table*}[!tbp]
\centering\small
\setlength{\tabcolsep}{5pt}
\caption{Mean losses on 320 new workloads. Each depth stratum has 64 roots and eight states per root at each budget $P$ (Low 16,384 and High 262,144). All values are scaled by $10^3$. Positive $G=H-F$ or $D=H^\prime-F$ favors $F$. The final column converts $D$ to edges or energy per spin before averaging and scaling.}
\label{tab:r6means}
\begin{tabular}{@{}llrrrrrrr@{}}\toprule
Stratum & $P$ & $H$ & $H^\prime$ & $F$ & B3 & $G$ & $D$ & $D$ in native units\\\midrule
MaxCut 2 & Low & $21.080$ & $13.739$ & $15.188$ & $15.310$ & $5.892$ & $-1.449$ & $-19.552$\\
 & High & $20.530$ & $14.028$ & $14.481$ & $14.585$ & $6.048$ & $-0.453$ & $-7.199$\\
Ising 1 & Low & $7.347$ & $7.215$ & $6.965$ & $6.849$ & $0.382$ & $0.250$ & $0.761$\\
 & High & $7.128$ & $7.128$ & $6.724$ & $6.651$ & $0.404$ & $0.404$ & $1.181$\\
Ising 2 & Low & $15.218$ & $11.575$ & $11.055$ & $11.139$ & $4.163$ & $0.520$ & $1.507$\\
 & High & $14.015$ & $11.110$ & $9.790$ & $9.790$ & $4.225$ & $1.320$ & $3.890$\\
XXZ 1 & Low & $16.509$ & $8.792$ & $12.230$ & $11.268$ & $4.278$ & $-3.438$ & $-17.697$\\
 & High & $16.392$ & $8.652$ & $11.837$ & $10.030$ & $4.555$ & $-3.185$ & $-16.375$\\
XXZ 2 & Low & $18.769$ & $10.741$ & $13.338$ & $13.338$ & $5.431$ & $-2.597$ & $-13.134$\\
 & High & $18.765$ & $10.571$ & $12.877$ & $12.877$ & $5.887$ & $-2.306$ & $-11.663$\\
\bottomrule\end{tabular}
\end{table*}

\subsection{Why fix the revised ranking before testing it?}\label{sec:r6}

Two explanations fit MAIN-144. The forest may rank plans well across many modes, or much of its apparent gain may reflect a weakness in the REMOTE ranking of $H$. Since MAIN-144 suggested $H^\prime$, we fixed the revised rule before obtaining any new outcomes. We retained the fitted models, estimator, capacity rules, retry cap and four profiles. Internal records P0, A and B identify the design, roster and prospective decisions in sequence, without an external timestamp (Section~\ref{app:r6design}).

Of 320 new eight-qubit workloads, 128 were XXZ chains and 64 each were depth-two MaxCut, depth-one Ising and depth-two Ising (Table~\ref{tab:r6means}). XXZ-96 was a separate earlier experiment. For each request all policies saw the same feasible plans. We scored the full menu and simulated the selected plans and prespecified alternatives. These observations support paired policy comparisons but generally leave the best attainable plan unknown.

\paragraph{The missing MaxCut stratum.}
For each root $r$, let $D_r$ be the mean loss of $H^\prime$ minus that of $F$ across 16 states. We planned to average $D_r$ and $T_r=D_r-\delta_r$ over four equally weighted MaxCut and Ising strata. The allowance $\delta_r$ is $.025/|E_r|$ for MaxCut and $.020/s_r$ for an eight-site spin chain. A positive lower limit for $D$ would favor $F$. A negative upper limit for $T$ would place the mean excess error of $H^\prime$ within the allowance. Both can hold at once.

After excluding familiar graphs, at most 22 depth-one MaxCut classes remained, below the required minimum of 24. The fixed search found no eligible new graph. Redistributing the missing quarter of the weight would change the target population. We therefore report separate descriptive comparisons for the 192 available workloads. The planned pooled $D$, $T$ and their simultaneous intervals are unavailable.

\paragraph{The independent XXZ panel.}
We gave equal weight to the two depths, with 64 chains each. Both budgets used the same 128 chains. Writing policy symbols for mean losses, we define
\[
 G=H-F,\quad D=H^\prime-F,\quad
 B=\mathrm{B3}-F,\quad Q=H^\prime-\mathrm{B3}.
\]
Positive $G$, $D$ or $B$ favors $F$. Negative $Q$ favors $H^\prime$ over B3. The four contrasts at each budget form one prespecified family of eight. Only the lower budget matches XXZ-96.

\subsection{Revising the REMOTE ranking reverses the~comparison on XXZ}\label{sec:r6findings}

On the same 128 simulated XXZ chains, changing the reference scheduler reversed the conclusion at both budgets. Global ranking reduced mean normalized error by 27.5\% and 29.7\% relative to $H$. Retaining every mode decision of $H$ and revising only its REMOTE ranking gave $H^\prime$, which reduced error by 23.6\% and 22.2\% relative to $F$. Each percentage uses the mean loss of the rule being replaced. The comparison with $H$ alone could not establish that $F$ chose better modes.

\begin{figure*}[!tbp]
\centering
\includegraphics[width=.99\textwidth]{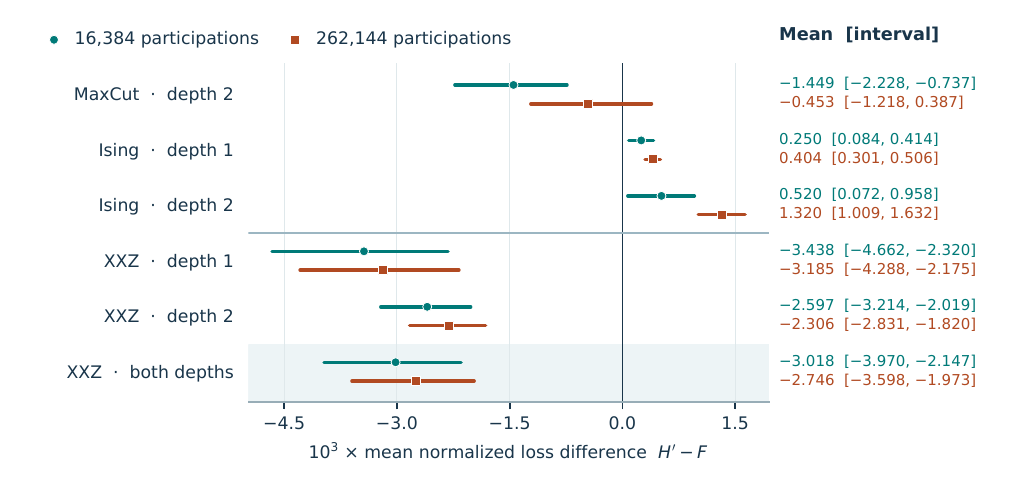}
\caption{Does the sign change with budget? Negative $D=H^\prime-F$ favors the revised heuristic. Each single-depth row uses 64 workloads and pointwise 95\% intervals. Only the combined XXZ row uses 128 chains and the simultaneous eight-contrast family. The missing MaxCut stratum prevents a pooled MAIN estimate.}
\label{fig:r6budget}
\end{figure*}

Figure~\ref{fig:r6budget} asks whether this reversal persists across depths and budgets. For XXZ the simultaneous intervals for $D$ were $[-.003970,-.002147]$ and $[-.003598,-.001973]$. The three available MaxCut and Ising strata have descriptive intervals (Table~\ref{tab:r6components}). Table~\ref{tab:r6x} gives the eight XXZ contrasts. All signs survived deletion of any one chain with equal depth weights restored.

\begin{table*}[!tbp]
\centering\small
\setlength{\tabcolsep}{5pt}
\caption{Descriptive comparisons on the three available MAIN strata. Each has 64 roots, pointwise 95\% intervals and normalized losses scaled by $10^3$. $D=H^\prime-F$ favors $F$ when positive. $J=H-H^\prime$. Budgets have equal weight except in $I_P$, high minus low $D$. $Y-W$ and $Y^\prime-W$ compare ranking with mode choice. Section~\ref{app:r6results} defines the feature controls.}
\label{tab:r6components}
\begin{tabular}{@{}lrrr@{}}\toprule
Contrast & MaxCut 2 & Ising 1 & Ising 2\\\midrule
$G$ & $5.970\, [4.099, 8.021]$ & $0.393\, [0.280, 0.504]$ & $4.194\, [3.231, 5.176]$\\
$J$ & $6.921\, [5.057, 8.939]$ & $0.066\, [0.012, 0.136]$ & $3.274\, [2.522, 4.046]$\\
$D$ & $-0.951\, [-1.667, -0.244]$ & $0.327\, [0.216, 0.437]$ & $0.920\, [0.606, 1.228]$\\
$T$ & $-2.792\, [-3.515, -2.088]$ & $-0.513\, [-0.625, -0.403]$ & $0.077\, [-0.234, 0.383]$\\
$B$ & $0.112\, [-0.110, 0.350]$ & $-0.094\, [-0.176, -0.026]$ & $0.042\, [-0.012, 0.105]$\\
$Q$ & $-1.064\, [-1.763, -0.361]$ & $0.421\, [0.324, 0.519]$ & $0.878\, [0.537, 1.210]$\\
$J-G/2$ & $3.936\, [2.901, 5.074]$ & $-0.130\, [-0.199, -0.057]$ & $1.177\, [0.866, 1.499]$\\
$Y-W$ & $6.215\, [4.501, 8.124]$ & $0.651\, [0.467, 0.863]$ & $-0.458\, [-0.751, -0.169]$\\
$Y'-W$ & $-0.971\, [-1.694, -0.352]$ & $0.474\, [0.350, 0.602]$ & $-0.547\, [-0.844, -0.255]$\\
$I_P$ & $0.996\, [0.434, 1.640]$ & $0.154\, [-0.006, 0.316]$ & $0.801\, [0.352, 1.251]$\\
$\mathrm{Masked}-\mathrm{Full}$ & $5.945\, [2.282, 10.325]$ & $0.020\, [-0.101, 0.136]$ & $0.007\, [-0.136, 0.152]$\\
\bottomrule\end{tabular}
\end{table*}

\begin{table}[!tbp]
\centering\fontsize{8}{9.5}\selectfont
\setlength{\tabcolsep}{2.1pt}
\caption{XXZ-128. Positive differences favor the second rule. The normalized intervals cover eight contrasts jointly at approximately 95\%. Energy per spin (Site) is descriptive. Both scales use a factor of $10^3$. Signs count chains. Low and High denote 16,384 and 262,144 participations.}
\label{tab:r6x}
\begin{tabular}{@{}llrrr@{}}\toprule
$P$ & Pair & Mean [interval] & Site & $+/{=}/{-}$\\\midrule
Low & $H-F$ & $4.855\, [3.655, 6.182]$ & $24.367$ & $115$/$0$/$13$\\
 & $H'-F$ & $-3.018\, [-3.970, -2.147]$ & $-15.416$ & $20$/$13$/$95$\\
 & $\mathrm{B3}-F$ & $-0.481\, [-0.880, -0.191]$ & $-2.456$ & $8$/$75$/$45$\\
 & $H'-\mathrm{B3}$ & $-2.537\, [-3.503, -1.597]$ & $-12.960$ & $24$/$8$/$96$\\
\midrule
High & $H-F$ & $5.221\, [4.019, 6.549]$ & $26.250$ & $120$/$0$/$8$\\
 & $H'-F$ & $-2.746\, [-3.598, -1.973]$ & $-14.019$ & $11$/$15$/$102$\\
 & $\mathrm{B3}-F$ & $-0.903\, [-1.493, -0.467]$ & $-4.569$ & $3$/$73$/$52$\\
 & $H'-\mathrm{B3}$ & $-1.842\, [-2.754, -0.961]$ & $-9.450$ & $26$/$7$/$95$\\
\bottomrule\end{tabular}
\end{table}

\begin{table*}[!tbp]
\centering\footnotesize\setlength{\tabcolsep}{3.5pt}
\caption{Post hoc XXZ-128 comparisons, scaled by $10^3$. $D_f=H^\prime-F$ on Full width. $D_o$ averages this difference over the other three profiles, where the modes agree. Negative $D_o$ favors $H^\prime$. Energy gain $(F-H^\prime)s_r/8$ uses all four profiles and reverses the sign. Paired intervals have approximate simultaneous 95\% coverage separately for four normalized contrasts and two energy gains. Signs count chains.}
\label{tab:r61profiles}
\begin{tabular}{@{}llrrrr@{}}\toprule
Contrast & Unit & $P=16{,}384$ [interval] & $+/{=}/{-}$ & $P=262{,}144$ [interval] & $+/{=}/{-}$\\\midrule
$D_o$ & Loss & $-3.047\,[-4.100, -2.087]$ & 14/36/78 & $-2.728\,[-3.663, -1.884]$ & 10/37/81\\
$D_f-D_o$ & Loss & $0.116\,[-0.891, 1.142]$ & 63/13/52 & $-0.070\,[-0.879, 0.760]$ & 56/15/57\\
Gain & Energy/spin & $15.416\,[11.676, 19.468]$ & 95/13/20 & $14.019\,[10.681, 17.630]$ & 102/15/11\\
\bottomrule\end{tabular}
\end{table*}

\paragraph{Do the modes have to differ?}
All 426 mode disagreements between $H^\prime$ and $F$ occurred on the Full width profile, 170 at depth one and 256 at depth two. The rules chose distinct plans within a common mode in another 908 of the 2,048 states. To remove mode disagreement, we excluded Full width in a post hoc analysis. In the remaining three profiles, $F$ and $H^\prime$ chose different plans in 886 of 1,536 states despite always agreeing on the mode. The mean $D$ remained negative at both budgets ($-.003047$ and $-.002728$). Both adjusted intervals exclude zero (Table~\ref{tab:r61profiles}). The entire difference on this subset comes from ranking within modes, including tie resolution. The intervals comparing Full width with the other profiles allow differences in either direction.

\paragraph{Does the B3 advantage recur?}
In order of increasing mean loss, both budgets gave $H^\prime$, B3, $F$, $H$ (Table~\ref{tab:r6x}). B3 improved on $F$ by .000481 and .000903 in normalized units. Again all disagreements were at depth one (Table~\ref{tab:r6dis}). At depth two B3 and $F$ chose identical plans. The descriptive B3 gains of .002456 and .004569 energy units per spin fall on opposite sides of the .0025 benchmark.

\begin{figure*}[!tbp]
\centering
\includegraphics[width=.99\textwidth]{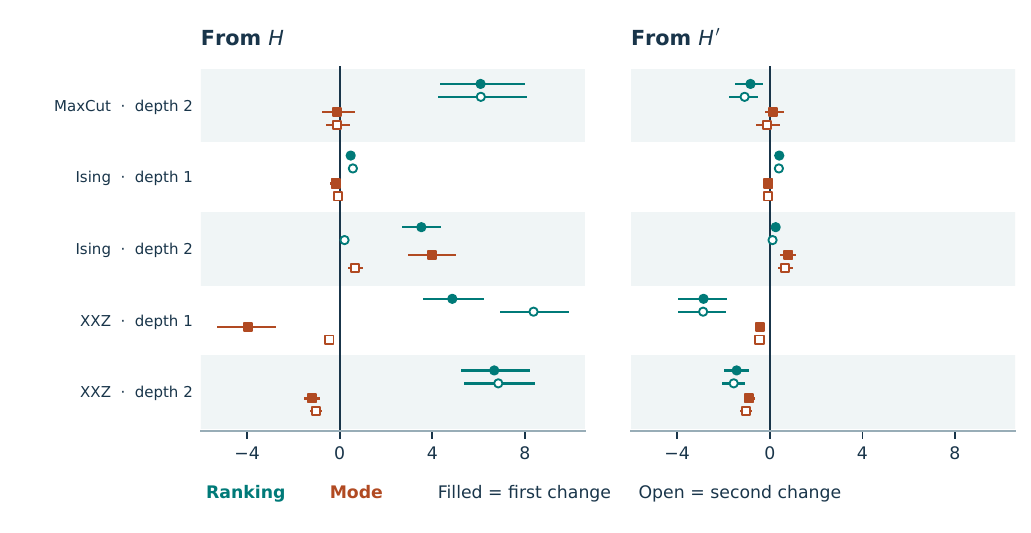}
\caption{Contributions to the gain of $F$ over $H$ (left) and $H^\prime$ (right). Filled markers show a decision changed first, open markers the same decision changed second. Positive values reduce normalized loss. Both panels use units of $10^{-3}$ and pointwise 95\% paired intervals on 64 roots per stratum, averaged over budgets.}
\label{fig:r6paths}
\end{figure*}

Figure~\ref{fig:r6paths} shows why agreement between B3 and $F$ at depth two leaves room for a better plan. Starting from $H^\prime$ on these XXZ chains, adopting the forest ranking raised loss by .001433 on average over budgets. Switching next to the forest's mode added .001018. Both steps increased loss in either order.

\paragraph{Where else does the ranking help?}
Averaging the two budgets, $H^\prime$ had lower loss on depth-two MaxCut ($D=-.000951$), while $F$ had lower loss at both Ising depths ($D=.000327$ and $.000920$). All three pointwise intervals exclude zero. The interval for $T$ lies below zero for MaxCut and depth-one Ising and includes zero for depth-two Ising. The smaller depth-one Ising advantage of $F$ is thus compatible with $H^\prime$ meeting the tolerance. For MaxCut the advantage of $H^\prime$ narrowed from .019552 to .007199 edge, with the high-budget interval for $D$ including zero. The advantage of $F$ on depth-two Ising grew from .001507 to .003890 per spin.

The gain from revising the control is $J=H-H^\prime$, so $G=J+D$. Averaging over substitution orders, the ranking contribution minus the mode contribution equals $Y-W$ for $H$ and $Y^\prime-W$ for $H^\prime$ (Section~\ref{app:paths}). On depth-two MaxCut it changed from .006215 to $-.000971$. On Ising it remained positive at depth one and negative at depth two. No pooled inference across the four planned strata is possible.

\paragraph{What did accuracy cost?}
For each XXZ chain we converted the reduction in normalized error to energy per spin by multiplying $F-H^\prime$ by $s_r/8$ before averaging. Here positive values favor $H^\prime$. Both post hoc lower limits across all four profiles exceed .0025 (Table~\ref{tab:r61profiles}).

In all 886 within-mode disagreements outside Full width, $F$ planned more packets requiring an entangled pair per REMOTE trial than $H^\prime$. Retries and early stops determine the actual number of link attempts. Averaged over all four profiles, $H^\prime$ needed fewer simulated attempts and less modeled time than $F$ and B3 at both budgets. Relative to $F$, it saved .233 and 2.702 modeled seconds per estimate while using roughly 11,800 and 410,100 more native CX gates. The CX difference was negative at depth one and positive at depth two. Against B3 the low-budget CX interval includes zero (Table~\ref{tab:r6work}). The model does not establish a speedup on hardware.

\paragraph{Population and prediction.}
At the common budget, mean losses for $H$, $F$ and B3 rose by about 30\% from XXZ-96 to XXZ-128, while the descriptive intervals for changes in $G$ and $B$ include zero (Table~\ref{tab:r61shift}). Larger scaled ideal energies were associated with larger errors. This post hoc association identifies no cause and uses ideal values unavailable to a planner. A separate check on 16 earlier chains examined possible changes in the evaluation process (Section~\ref{app:r6results}).

On alternatives specified independently of the forest's winning plan, its forecasts of loss differences improved on predicting zero in the three available MaxCut and Ising strata. On XXZ the mean absolute forecast error was .09709, compared with .02179 for zero and .04280 for a training constant. Removing 40 predictors raised mean loss by .005945 on depth-two MaxCut and lowered it by .001901 on XXZ. The pointwise intervals for Ising included zero. The contrast concerns the entire feature block (Tables~\ref{tab:r6cal} and~\ref{tab:r6alt}).

\Needspace{9\baselineskip}
\subsection{What can local hardware establish?}

\paragraph{IBM Kingston measurements on ten workloads.}
Only DIRECT and CUT were available. On every depth-two Ising chain, $H$ and $F$ chose different CUT reconstructions. The absence of REMOTE made $H^\prime$ identical to $H$. B3 and the task/context control matched all ten choices of $F$. The pilot could compare local reconstructions with each other and with DIRECT, but could not test interprocessor REMOTE.

Each selected plan supplied one estimate from 16,384 shots per chain. Mean normalized losses were .016109 for $F$, .020915 for $H$ and .017680 for pilot DIRECT. Against each control $F$ won seven of ten pairs. One-sided paired tests gave $p=.029891$ and $.209735$, respectively (Table~\ref{app:pilotresults}). Their maximum, $.209735$, exceeded the .05 criterion for superiority over both.

For these plans the E1 calibration model predicted a central 95\% range $[.004843,.009465]$ for the mean gain over DIRECT. The measured gain of .001571 fell below this range. One return per plan and chain cannot identify the source of the discrepancy (Section~\ref{app:calibration}).

\paragraph{E1 model bounds on 66 other workloads.}
A separate analysis changed the calibration and used a specialized DIRECT plan with 28 CZ gates per basis, compared with 61 in the pilot. No paired hardware outcomes were available on these 66 chains. The bounds describe expected loss under E1 (Section~\ref{app:e1}).

In 19 cases both rules chose CUT but used different reconstructions. For all 19, E1 gave $R_x(\mathrm{DIRECT})<R_x(F)<R_x(H)$. The forest chose a more accurate reconstruction than $H$, yet the specialized intact plan had lower expected loss than either. This is the distinction in the opening example. In 45 other cases $F$ switched from the CUT choice of $H$ to DIRECT. Both chose DIRECT in two. Across the panel the mean gain of $F$ lay in $[.001028,.002046]$ against B3 and $[-.000797,-.000619]$ against specialized DIRECT.

A practical evaluation should therefore test a new selector against a reference with competitive implementations and a strong ranking within each mode. The next question is whether a selector that does well on average also protects users against large errors.

\Needspace{10\baselineskip}
\section{RQ2. Does predicting excess loss improve the tail?}\label{sec:riskresults}

\subsection{Which errors should a scheduler penalize?}

Two schedulers with similar mean error can behave very differently on the requests with the largest errors. We tested whether adding a penalty for predicted loss above a threshold could reduce the mean of these extreme errors by 10\% relative to mean-only selection.

For each policy $\pi$ separately, we average its worst 5\% of \emph{complete estimates}, taking only the required mass at the cutoff. We express error in units of the workload tolerance $\epsilon_r$, set to $0.25$ edge for MaxCut and $0.20$ total energy for an eight-site Ising chain. Let $e_r=\epsilon_r/s_r$ and $Z=L/e_r$. For a candidate cutoff $u$, $(Z-u)_+=\max(Z-u,0)$. The upper-tail mean, or conditional value at risk, is \cite{rockafellar,rockafellargeneral}
\begin{equation}\label{eq:cvar}
 C_\pi=\min_u\left\{u+20\,\mathbb E_\pi[(Z-u)_+]\right\}.
\end{equation}
Pairing is used for inference. Taking the tail of paired differences would instead identify unusually large disagreements. The outcomes here are estimates reconstructed from many measurements. Some variational algorithms apply CVaR to individual measured costs \cite{barkoutsos}.

The mean-only policy minimizes predicted mean loss. Coarse-risk and full-risk policies add an excess-loss penalty to the same mean forecast. The coarse model uses fewer features and shallower trees. The comparison also includes differences in fitted operating points (Section~\ref{app:stat}). The first simulation study (V10) used 512 held-out workloads and informed the design of V11, which used 384 previously unused workloads. Both sampled connected MaxCut graphs without the depth-one separator constraint of MAIN.

\subsection{What the intervals exclude}

Let $C_m,C_c,C_f$ denote the tail means of the mean-only, coarse-risk and full-risk policies. A 10\% reduction relative to mean-only selection requires $0.9C_m-C_f\geq 0$. The approximate simultaneous 95\% intervals for that margin were $[-0.37254,-0.13642]$ in V10 and $[-0.21845,-0.07971]$ in V11. Under the six-contrast procedure used separately in each study, both intervals exclude the target. The upper limits on the relative reduction were 2.65\% and 4.75\%, respectively (Table~\ref{app:tails}).

Smaller benefits and worse tail performance remain plausible. The estimated $C_m-C_f$ was $-0.06594$ in V10 and $0.00826$ in V11. Both intervals include zero. A separate absolute criterion required lower limits above $0.05$ tolerance units against \emph{both} mean-only and coarse-risk selection. Neither study met it. Against mean-only selection, .05 lies just above the V10 interval and inside the V11 interval. Section~\ref{app:diagnostics} checks sensitivity to influential workloads and sampling without replacement. These limits apply to the tested penalties and populations.

\Needspace{8\baselineskip}
\section{RQ3. When does resource management improve accuracy?}\label{sec:seqresults}

At intermediate link scarcity, changing the accounting rule and retry limits lowered mean loss by 32.83\% while raising expected link attempts by 15.9\%. Holding those rules fixed, exact planning added little over a controller that already valued future demand. What made the rules so consequential?

\subsection{Admission, settlement and continuation}

Consider two services that reserve the same maximum number of link attempts before admitting a request. One charges the full reservation. The other charges every attempt actually made, including failures. If a shared pair arrives early, the second service may retain enough capacity to offer REMOTE to the next user.

The model serves one request per 100\,ms slot for 24 slots. Each request draws from 12 fixed depth-one MaxCut graphs on five or six sites. Two five-site modules share one link. Only five-site jobs fit intact. At $P=1{,}024$ participations, REMOTE uses $N=512$ trials. Each trial needs $k_s\in\{1,2\}$ sequential link openings. An attempt succeeds independently with probability $p=0.55$, with delivered-pair fidelity $0.995$. A cap of $m$ attempts per opening gives trial success probability $[1-(1-p)^m]^{k_s}$.

Both contracts require a balance $b$ covering the maximum reservation $h_a=Nk_sm$ for REMOTE action $a$. Booking debits $D_a=h_a$. Settlement debits the number of attempts issued. DIRECT and CUT use no link rights. With $t$ requests remaining, a grant $G_t$ follows the debit, up to capacity $b_{\max}$. The next balance $b'$ determines the minimum expected loss $V_{t-1}(b')$ over the remaining requests. The cost $Q_t$ of choosing $a$ for request $x$ includes this continuation value. Thus
\begin{align}
 b'&=\min(b_{\max},b-D_a+G_t),\label{eq:balance}\\
 Q_t(x,b,a)&=\mathbb E[L+V_{t-1}(b')\mid x,b,a].\label{eq:bellman}
\end{align}
Starting from $V_0=0$, we minimize Eq.~\eqref{eq:bellman} over feasible actions and average over arrivals to obtain $V_t$ \cite{sutton}. Online controllers see the request and balance. Future jobs, grants and outcomes remain unknown.

\subsection{Changing the planner under fixed rules}

With booking and a fixed cap of four, greedy selection ignores the value of conserving attempts. Under persistent scarcity, exact dynamic programming reduced its expected error by $0.01841$ edge per request (paired 95\% interval $[0.01762,0.01918]$). Against a discounted inventory controller that accounts for future demand, the gain shrank to $0.00035$ edge $[0.00015,0.00055]$. At intermediate scarcity the corresponding gains were $0.00109$ and $-0.00000087$ edge. The inventory comparison met neither the $0.010$-edge nor the 5\% normalized improvement requirement (Section~\ref{app:sequential}).

\subsection{Changing the rules under a fixed planner}

We next held the optimization method fixed and integrated REMOTE outcomes in all four combinations of accounting rule and retry menu. Flexible caps $\{1,2,4\}$ can make a plan feasible now. Actual-use settlement can preserve options for later jobs. Since either change lets the optimum emulate the old policy (Section~\ref{app:sequential}), the empirical questions are how much accuracy improves and how much extra link use it requires.

Relative to booking at cap four, the combined change at intermediate scarcity reduced mean normalized loss from .011531 to .007745. Expected issued attempts rose from 566.36 to 656.44 per request. The effects overlap. Settlement alone saved .00328954 at cap four but only .00022194 with flexible caps, a difference of .00306760.

Under persistent scarcity, the same changes reduced mean normalized loss per request from 0.025615 to 0.011182 (56.35\%) and raised expected link attempts from 205.29 to 395.51 per request (92.66\%, Figure~\ref{fig:factorial}). With settlement and flexible caps in place, exact planning improved on the best tested conventional controller by only $2.73\times10^{-7}$ edge per request at intermediate scarcity and $9.61\times10^{-6}$ under persistent scarcity (Table~\ref{app:planners}).

\subsection{Feedback within a request}\label{sec:adaptresults}

Can the remaining balance guide retries even before the current estimate is complete? We evaluated feedback between trials under known outcome laws, using the ideal target during optimization. For a final request with mandatory REMOTE and a scarce balance, replacing a single cap with a predetermined mix saved .00598 edge. Resource feedback saved a further .00849 edge.

We then varied the planning horizon. With DIRECT and CUT available where feasible at the scarce entry balance, adding the predetermined mix and resource-feedback policies improved the terminal decision by 0.007349 native-edge equivalents. With 23 subsequent requests remaining, the corresponding gain fell to zero. Only the entry decision varied under a common continuation rule. The zero gain applies to these two policies. Section~\ref{app:bounds} gives separate bounds for score feedback.

\section{Discussion and limitations}\label{sec:limits}

\paragraph{Implications for scheduler design.}
An engineer deciding whether to add a mode classifier can first test the ranker inside each feasible mode. Generate the physical plans once, score them on the full menu, and give the global and mode-first selectors the same scores. Log the feasible modes, chosen plan, tie resolution and resource use for each request. Where the two selectors agree, the tested classifier leaves the plan unchanged. Where they disagree, paired execution can measure the value of that choice. Check predicted gains separately before using them to justify extra work.

\paragraph{Implications for evaluation.}
A better implementation can make a mode attractive without improving the scheduler's ability to choose among modes. Reporting both substitution orders exposes that dependence. If a system introduces a new execution mode, first compare selectors on a shared menu, then report the effect of expanding it. Specify the reference ranker, physical recipes and budget in each comparison.

\paragraph{Accuracy, reliability and resource use.}
The mean loss of one request, a policy's worst returns and the opportunity cost imposed on later users answer different engineering questions. A deployment concerned with large errors needs a separate tail criterion. A shared service should record both reservations and issued attempts, and compare controllers under the same accounting rules. The tail and service studies used their own workloads and controls. They do not constitute a test of a single integrated scheduler.

\paragraph{What the XXZ menus can distinguish.}
In a post hoc check across all four profiles, we kept the mode of $H$ and its 24 DIRECT and 488 CUT plans. In all 1,536 states where $H^\prime$ used REMOTE, the plan with the shortest modeled time was unique and matched $H^\prime$. Here those states happened to coincide with the three profiles retained in Section~\ref{sec:r6findings}. One check selects by mode, the other by profile. These menus cannot separate the value of the physical score $S$ from that of ranking REMOTE plans by modeled time alone.

\paragraph{Limits of the physical evidence.}
The XXZ result persisted on 12 fixed chains per depth in the good-link sensitivity study when DIRECT improved and under each redistribution of Bell errors. Improving DIRECT reversed the low-budget contrast on depth-two MaxCut. For depth-one Ising, assigning residual Bell errors to $Z$ gave a low-budget estimate of $-.000009$ (Table~\ref{tab:r6stress}). With 12 roots per stratum and a single profile, these checks cannot establish how often such reversals occur on devices.

Kingston compared local implementations at one calibration. A separate offline screen of single-QPU gate teleportation found no robust win on ten graphs. Even retrospective selection left little scope to beat prospective CUT on that menu (Section~\ref{app:teleport}). REMOTE between modules requires a supplied entangled link. Its results depend on the assumed delivery process, noise and available ports.

\paragraph{Classical cost and scale.}
The five- to eight-qubit cases are classically tractable. Depth-one MaxCut even admits an analytical ideal expectation \cite{wangqaoa}. Classical evaluation is a practical competitor for the scalar itself. The joint-cut search examines 35 balanced partitions at eight qubits, a count that grows as $\binom{n-1}{n/2-1}$ at even width $n$. Scoring $A$ materialized plans with $N_{\rm tree}$ trees of maximum depth $d_{\max}$ costs $O(A N_{\rm tree}d_{\max})$ plus ordering. Our timing records separate classical menu construction and simulated physical execution. They exclude cloud queues and device calibration. The experiments establish neither an end-to-end latency advantage nor scalability.

\paragraph{How much room remains for adaptive planning?}
A prospective test could construct menus where $S$ and modeled time disagree, then freeze a two-stage selector that chooses a mode and ranks its plans. Compare it with global selection using the same ranker and with a time-based control on fresh workloads. On tractable menus, use independent repeats to construct simultaneous intervals for all plans' expected losses and bound the regret remaining after each decision. Separate the data used to identify promising plans from the returns used to assess them. A further comparison could allow decisions to adapt to observed link use, charging for feedback and the options lost on later requests. Interprocessor measurements would be needed to test the REMOTE conclusions on hardware.

\Needspace{6\baselineskip}
\section{Conclusion}

An accuracy gain over a reference scheduler does not establish better mode selection. Exchanging mode choice and within-mode ranking in both orders on the same requests showed how much the contribution of each decision depends on the other. On 128 simulated XXZ chains, global ranking outperformed the initial physical heuristic at both budgets. Changing only how the heuristic ranked REMOTE plans reversed both comparisons. The revised heuristic retained its advantage on the three profiles where the modes always agreed. On simulated Ising workloads, global ranking had lower mean loss than the revised heuristic at both depths, averaged over budgets. The local Kingston pilot did not establish joint superiority of global ranking over both controls.

The two tail studies ruled out the targeted 10\% reduction in mean loss among the worst 5\% of returns, leaving smaller effects unresolved. In the sequential model, flexible retries and charging for actual attempts improved accuracy but consumed more link capacity. Under those rules, exact planning added little over a strong conventional controller. A practical evaluation should therefore match feasible plans, test each ranking and account for the resources consumed. The next step is to quantify how much error remains avoidable after two-stage selection and whether adapting to feedback is worth its cost.

\paragraph{Data and code availability.}
The data and code, including the R6.2 reproduction package, are available on request from the corresponding author.

\begingroup
\renewcommand{\baselinestretch}{.98}\footnotesize
\let\preprintbibliography\thebibliography
\renewcommand{\thebibliography}[1]{%
  \preprintbibliography{#1}%
  \setlength{\itemsep}{1.1pt plus .2pt minus .2pt}%
  \addcontentsline{toc}{section}{References}}
\bibliographystyle{unsrt}
\bibliography{references}
\endgroup

\flushcolsend
\clearpage
\raggedcolsend
\setlength{\parskip}{1pt plus .5pt}
\renewcommand{\dblfloatpagefraction}{.91}
\setcounter{figure}{0}
\renewcommand{\thefigure}{S\arabic{figure}}
\renewcommand{\theHfigure}{supp.\arabic{figure}}
\setlength{\parskip}{0pt}
\renewcommand{\arraystretch}{1.04}
\setlength{\dbltextfloatsep}{9pt plus 1pt minus 1pt}
\setlength{\dblfloatsep}{7pt plus 1pt minus 1pt}
\captionsetup{font=footnotesize}
\renewcommand{\baselinestretch}{.96}\normalsize
\setcounter{section}{0}
\setcounter{table}{0}
\setcounter{equation}{0}
\renewcommand{\thesection}{S\arabic{section}}
\renewcommand{\thetable}{S\arabic{table}}
\renewcommand{\theequation}{S\arabic{equation}}
\renewcommand{\theHsection}{supp.\arabic{section}}
\renewcommand{\theHtable}{supp.\arabic{table}}
\renewcommand{\theHequation}{supp.\arabic{equation}}
\twocolumn[{%
\phantomsection
\addcontentsline{toc}{section}{Supplementary material}
{\centering\headingface\large\scshape Supplementary material\par}
\vspace{9pt}
}]

\small
\section{Workloads and feasible plans}\label{app:contexts}

All eight-qubit benchmarks retain every observable term, including those crossing a partition, at fixed angles. Section~\ref{app:sequential} describes the smaller service catalog.

\paragraph{MaxCut and Ising.}
We draw eight points uniformly in the unit square and a connection radius uniformly in $[.40,.70)$, retaining connected graphs outside previously exposed isomorphism classes. Only depth-one MAIN requires a balanced partition with exactly two disjoint crossing edges. Both risk tests omit this condition. Starting from $|+\rangle^{\otimes8}$, each layer applies $R_{ZZ}(2\gamma)$ on all edges, then $R_X(2\beta)$ on all qubits \cite{farhi,wangqaoa}. Under $R_{ZZ}(\theta)=\exp(-i\theta ZZ/2)$ the edge rotations implement $\exp(-i\gamma_C C)$ up to global phase for $C=\sum_{ij\in E}(I-Z_iZ_j)/2$ and $\gamma_C=-2\gamma$. MAIN draws $\gamma,\beta$ independently and uniformly in $[.15,1.2)$ and $[.15,.8)$ radians. For the open Ising energy $-\sum_i J_i Z_iZ_{i+1}-\sum_i h_i X_i$, we draw $J_i\in[.4,1.2)$ and $h_i\in[.3,1.3)$ independently and uniformly, rounding to $.001$. From the same initial state each layer applies $R_{ZZ}(-\alpha J_i)$ then $R_X(-\beta h_i)$ with the same cost and mixer angle ranges \cite{wiersema}. Two groups measure the $Z$ and $X$ terms.

\paragraph{Transfer to XXZ.}
The energy is $\sum_i[J_i^{xy}(X_iX_{i+1}+Y_iY_{i+1})+J_i^z Z_iZ_{i+1}]+\sum_i h_iZ_i$. Independent uniform draws of $J_i^{xy},J_i^z,h_i$ use $[.6,1.2)$, $[.4,1.4)$ and $[-.35,.35)$, rounded to $.001$. Starting from a N\'eel state with odd sites excited (zero-based), each layer applies exchange on even and then odd bonds, all $ZZ$ rotations and local $Z$ terms. Each layer draws four independent angles uniformly in $[.15,.85)$. On a bond of parity $b$, apply $R_{XX}$ then $R_{YY}$ at $2t_b J_i^{xy}$. The last two blocks use $R_{ZZ}(2t_{zz}J_i^z)$ and $R_Z(2t_z h_i)$. The three measurement bases for XXZ are $X$, $Y$ and $Z$. Both spin families use twice the sum of absolute Pauli coefficients as the loss scale.

\begin{table*}[!bp]
\centering\small\setlength{\tabcolsep}{6pt}
\caption{Hypothetical execution profiles for MAIN and XXZ. The generation time excludes two resets per attempt. Fidelity refers to a delivered pair.}
\label{app:profiles}
\begin{tabular}{@{}llrrrr@{}}\toprule
Profile & Module & $p_{\rm CX}$ & Fidelity & Herald probability & Generation ($\mu$s)\\\midrule
Good link & 5 sites, full & .004 & .995 & .95 & 2\\
Weaker link & 5 sites, full & .004 & .930 & .85 & 2\\
Full width & 8 sites, line & .010 & .980 & .90 & 2\\
High-quality link & 5 sites, full & .004 & .999 & .95 & 5\\\bottomrule
\end{tabular}
\end{table*}

\paragraph{Physical assumptions.}
All profiles in Table~\ref{app:profiles} give DIRECT an eight-site line with $p_{\rm CX}=.020$. Only the full-width profile also permits DIRECT on a module. The one-qubit, readout and reset errors are $.0003,.003,.001$. After a native gate on $A$, the depolarizing channel replaces $\rho$ by $(1-p)\rho+p(I_A/d_A)\otimes\mathrm{Tr}_A\rho$, with $d_A=4$ for CX and $2$ for $X$, $SX$ or $R_Z$. Thus $p_{\rm CX}$ is the replacement probability. Readout flips a bit symmetrically. Reset prepares one with the stated reset error. The respective durations are $.05,1,1\,\mu$s, with $.3\,\mu$s per CX, a $.5\,\mu$s classical delay and memory times $(T_1,T_2)=(8,5)$ ms. A delivered pair places mass $F_{\rm link}$ on $|\Phi^+\rangle$ and equal remaining mass on the other Bell states. The model propagates noise, waits, measurement and feed-forward before drawing finite counts.

\paragraph{Signed reconstruction.}
For independent settings with coefficients $c_j$ and grouped score bounds $\Lambda_j$, a variance proxy is $\sum_j(|c_j|\Lambda_j)^2/n_j$. Reserve one trial per required setting, then allocate the remainder by largest remainders with weights $|c_j|\Lambda_j$. Shared records require covariance terms, and products across fragments require second moments. The joint CUT recipe uses four diagonal and twelve interference terms for two disjoint, dependency-compatible crossing rotations. A flag qubit selects the branches coherently. Both flag outcomes enter the signed sum. The absolute coefficient sum is $2\prod_{i=1}^2(1+|\sin\theta_i|)-1$ \cite{schmitt}. The menu excludes the ancilla-free alternative of Ufrecht et al.\ \cite{ufrecht}.

\paragraph{Survival.}
For independent attempts with success probability $p$ and cap $m$, an opening succeeds with probability $q=1-(1-p)^m$. The MAIN and XXZ cap is eight. Plans may teleport a gate or group operations that share a control. With $k$ sequential openings, trial survival is $q^k$ and the expected number of delivered pairs is $\sum_{j=1}^k q^j$. Earlier deliveries still count when a later opening fails. For independent groups with $n_g$ trials and $k_g$ openings, the probability that every group returns at least one score is $\prod_g[1-(1-q^{k_g})^{n_g}]$.

\paragraph{Joint sampling and reached work.}
The full archive stores native QPY instructions, ordered settings, allocations, decoder coefficients and joint histograms. Substitutions, feature controls and mode representatives share returns for identical actions in a state. Settings use distinct streams. A parity-only bit can be compressed into the first flag position after checks for unique writes and no subsequent control. We multiply independent fragment estimates per coefficient before summing and project the final scalar once in Eq.~\eqref{eq:loss}.

REMOTE stops at the first failed opening. For $j$ deliveries with $d$ extra attempts before a stop or completion, each ordered successful history has probability factor $p^j(1-p)^d$. A stop adds $(1-p)^8$. Multiplicities are coefficients of $(1+z+\cdots+z^7)^j$. We sample trial counts by stopping position and total retries. For a completed trial, let $A_{i-1,d}$ sum the density matrices reaching delivery $i$ after $d$ misses. With one-attempt product memory channel $\mathcal T$, the sum after waiting is
\[
 U_{i,d}=\sum_{a=0}^{\min(7,d)}\mathcal T^{a+1}(A_{i-1,d-a}).
\]
We apply the corrected instrument and scheduled local operations to each sum. All data wires share a wait in each term. Dividing by the final multiplicity gives the conditional state for joint readout. Higher retry totals cannot contribute to smaller totals. This preserves dependence between work and output. Failed trials incur attempts through the stop and yield no terminal readout.

\paragraph{Verification.}
Independent Pauli rotations and a circuit statevector check each ideal. In small noiseless cases, DIRECT, signed CUT (including a two-edge joint decomposition) and both REMOTE protocols reproduced normalized expectations within $10^{-10}$. Swaps, sign changes and inverted feed-forward broke the checks. Sampled coefficients used a separate finite-sample criterion. Summing over retry totals agreed with the historical conditional simulator within $5\times10^{-16}$ for three implementations. We separately test missing groups and zero survivors. These checks assume the specified channels.

\paragraph{Reconstruction precision.}
Large CUT coefficients can push raw estimates far outside the physical range. After measurement, independent reconstruction found 44 normalized raw discrepancies above $10^{-12}$. Exact rational evaluation of the recorded coefficients and empirical fractions placed both floating-point results within rounding bounds. Projection reduced the maximum normalized difference to $2.09\times10^{-15}$. We retained the $10^{-12}$ tolerance for projected estimates and losses and archived the original counts and losses.

\section{Evaluation samples and inference}\label{app:stat}

\paragraph{MAIN-144.}
Each family--depth stratum had 36 equally weighted roots and one quarter of total mass. Each root crossed four profiles, two budgets and two recipes (16 states), with four complete returns per feasible plan. Each paired resample kept roots intact. The eight original endpoints used 50,000 stratified percentile draws and tails $.05/16$ (seeds 2026101045--2026101048). Intervals for the retrospective MAIN-144 substitutions in Section~\ref{app:ranking} condition on fitted models and omit comparison selection.

\paragraph{XXZ-96.}
The transfer test used 48 chains per depth, four profiles, two recipes and $P=16{,}384$, retaining fits and features without extra guards. Each selected plan supplied four returns. For both primary controls in Table~\ref{app:xxz}, 50,000 paired root draws stratified by depth (seed 2026112443) gave $98.75\%$ marginal intervals. Success required positive normalized lower limits against both and a lower limit above $.0025$ energy per site against at least one. Corresponding point criteria had to survive each single and paired deletion at fixed depth weights.

\begin{table}[!htbp]
\centering\fontsize{8.5}{10.2}\selectfont\setlength{\tabcolsep}{2.25pt}
\caption{XXZ-96 mean projected loss. Only calibrated physics and B3 were primary controls for $F$.}
\label{app:xxz}
\begin{tabular}{@{}lrr@{}}\toprule
Procedure & Normalized & Energy per site\\\midrule
Global ranking $F$ & .009891 & .050044\\
Calibrated physics $H$ & .013569 & .068530\\
Mode-first with shared ranker (B3) & .009496 & .048075\\\midrule
Task/context with own ranker & .049193 & .249248\\
Optimized DIRECT & .012422 & .062745\\
Original physical score & .013088 & .066427\\\bottomrule
\end{tabular}
\end{table}

All of the B3 minus $F$ difference arose from 96 disagreements (conditional mean $-.00315540$). The full-width, good-link, high-quality and weaker-link profiles contributed 68, 8, 6 and 14, respectively. Across 96 single and 4,560 paired root deletions, minimum gains over $H$ were $.003455$ and $.003257$. Maximum gains over B3 were $-.000288$ and $-.000206$, precluding joint success.

In 338 states $H$ chose REMOTE and $S$ chose CUT, leaving the REMOTE minimum of $S$ unidentified by those choices. Replaying 11,328 feasible plans recovered all archived $H,S,F$ and B3 choices and identified 576 changes from $H$ to $H^\prime$. The six evaluated policies lacked returns for 250 required choices. Excluding these states would change the target population.

\paragraph{Resources and failures.}
At fixed budgets (Table~\ref{app:historiccost}), time and delivered pairs include work before herald failure. Native CX counts cover the full scheduled path. For general sessions we add only the protocol boundary, since native counts include payload and transport.

\begin{table}[!htbp]
\centering\fontsize{8.5}{10}\selectfont\setlength{\tabcolsep}{3pt}
\caption{Historical resource use per requested estimate. Time is expected total sequential duration, CX is planned native work and pairs are expected deliveries. The last column counts lost individual outputs across 4,608 returns per MAIN-144 row. XXZ-96 retained no such count in its scored table.}
\label{app:historiccost}
\begin{tabular}{@{}llrrrr@{}}\toprule
Panel & Rule & Time (s) & CX ($10^3$) & Pairs ($10^3$) & Lost\\\midrule
\multicolumn{6}{@{}l}{$P=16{,}384$}\\
MAIN & $H$ & .806 & 485.7 & 61.8 & 24\\
 & $H^\prime$ & .449 & 404.5 & 23.4 & 12\\
 & $F$ & .420 & 362.3 & 22.1 & 11\\
 & B3 & .408 & 335.4 & 21.9 & 9\\
XXZ & $H$ & 1.337 & 662.8 & 110.6 & ---\\
 & $F$ & .808 & 439.8 & 61.8 & ---\\
 & B3 & .796 & 453.2 & 58.5 & ---\\\midrule
\multicolumn{6}{@{}l}{$P=262{,}144$}\\
MAIN & $H$ & 11.855 & 7,234.3 & 869.7 & 353\\
 & $H^\prime$ & 7.021 & 6,698.4 & 333.8 & 144\\
 & $F$ & 6.474 & 5,716.2 & 327.5 & 115\\
 & B3 & 6.479 & 5,272.7 & 351.3 & 130\\\bottomrule
\end{tabular}
\end{table}

MAIN-144 lost 2,524 individual outputs across 1,980 returns, with survivors in every group. All 143,552 MAIN-144 and 13,552 distinct XXZ-96 returns were complete. These data cannot assess the unit failure penalty in Eq.~\eqref{eq:loss}.

\paragraph{Tail-risk tests.}
Each root crosses the good-link and full-width profiles with both budgets at recipe index zero. We used eight returns per state and policy. Admission caps modeled time, native CX and qubit-trial capacity at $260P\,\mu$s, $800P$ and $8P$. V10 sampled 128 of 256 roots per stratum without replacement. These 512 roots informed V11, which sampled 96 of the remaining 128 per stratum. V11 inference conditions on this split. Each policy supplied 16,384 and 12,288 test returns, respectively.

Coarse and full risk add $\lambda(.0143370119)\widehat{\mathbb E[(Z-\tau)_+]}$ to the common mean-only forecast for tolerance-scaled loss $Z$. Each head uses 256 extremely randomized trees \cite{extratrees}. Mean and full excess use 521 inputs and minimum leaves of eight and sixteen, respectively. Coarse excess uses 264 inputs, leaf size eight and depth at most four. Both tests use the V10 scale .0143370119. V10 used four folds of 12 training and four held-out roots, refitting on all 16 training roots. V11 averaged two disjoint 128-root fits per target and calibrated on 64 separate roots. Fixed $(\tau,\lambda)$ values were $(1,3)$ then $(1,4)$ for full risk and $(.5,1)$ for coarse risk throughout. The contrasts include these calibration choices. See Section~\ref{app:diagnostics} for endpoint families.

\subsection{The new workloads and the unit of inference}\label{app:r6design}

\paragraph{Three internal commitments.}
P0 fixed the sampling law, master seed, analysis families, comparisons and stopping limits. A fixed the roster, weights, cutoffs, contexts, model arrays and physical specification. B fixed menus, scores, decisions, schedules and repeat addresses. The records include local UTC times and preceding digests without external timestamps. Selection excludes test labels and ideal values. Two implementations verify the eight principal rules. Independent analyses check paired contrasts and intervals.

\paragraph{Compiler reproducibility.}
Plan identifiers include serialized register labels. Before measurement, we found that prior compilations in a worker could change automatic CUT register names and thus break ties differently. We discarded all preliminary menus, retained the original compiler and workload manifest, and generated plans and identifiers in a fresh process per root. We fixed choices at B before generating test ideals or measurements.

\paragraph{Prior exposure.}
From 2,646 sources and 4,666 exclusion identifiers we recovered 4,128 explicit eight-site keys. For graphs we minimize adjacency codes over permutations within ordered degree classes and check exact isomorphism across angles and depths. For spin chains the key is the smaller of the bond and field tuple in integer thousandths and its reversal. Both XXZ coupling arrays reverse with the fields. Some manifests retained only identifiers. Independence checks cover the recovered register and new panels. Graph censuses and geometry witnesses without workloads are separate.

For depth-one MaxCut, fixing two disjoint cross edges across a balanced split and enumerating $2^{12}$ internal edge sets yielded 2,204 connected graphs in 228 isomorphism classes before geometric restrictions. P0 recorded this bound. Prior exposure excluded 206 classes, leaving at most 22 against a minimum of 24. Enumeration served only as a check. Looking up every labeled member independently reproduced all proposal frequencies. Of five million proposals, 1,253,671 were disconnected and 3,648,514 failed the separator test. The remaining 97,815 covered 199 previously exposed classes. The search left the geometric realizability of other classes open. The later roster lock (A) recorded the consolidated exclusions and zero yield before test outcomes. The records cannot establish when investigators first recognized the shortfall.
\par Depth two accepted the first 64 unseen connected classes in 2,054 proposals. Each of four spin strata accepted its first 64 proposals. Accepted strata share no structural keys. Sequential duplicate rejection changes inclusion probabilities. Graph intervals describe this finite sampling scheme without replacement.
Holding the depth-two MaxCut graphs, angles, profiles and recipes fixed, we resampled four paired repeats with replacement within each state (10,000 draws, seed 61260705). The mean $D$ was $-.000951$ with pointwise 95\% interval $[-.001083,-.000817]$. This describes repeat variability only. For four observations the bootstrap variance of the mean is $3/4$ of $s^2/4$, where $s^2$ is the unbiased sample variance. As a sensitivity check, scaling deviations from the mean by $\sqrt{4/3}$ gave $[-.001103,-.000797]$. The XXZ whole-root bootstrap used no such adjustment.

\paragraph{Precision.}
For the two primary contrasts the planned half-width was $z_{.9875}\sqrt{\sum_h w_h^2 s_h^2/n_h}$, using historical paired root standard deviations $s_h$ and a retrospective control. At 64 roots per stratum this gives .000270 for $D$ and .000281 for $T$, rising to .000405 and .000421 for standard deviations scaled by 1.5. For $B$ on XXZ at 16,384 with eight contrasts the planned half-width was .000360. Identical depth-two plans gave zero historical variance there. Historical variance for $D$ was unavailable.

\paragraph{Inference.}
Within each workload we average projected losses over four independent returns per plan, then over eight profile--recipe states per budget. Both budgets use the same roots. We pair whole roots in 100,000 PCG64 draws (seed 61260701 for retained strata, 61260702 for XXZ), sorting by identifier within each ordered stratum. All endpoints share indices. For family size $K$, linear percentile quantiles $.025/K$ and $1-.025/K$ give approximate within-family coverage conditional on training.

The 320 roots yielded 5,120 nominal states. Selectors saw lower DIRECT error in 240 further menus. Three hidden link perturbations added 720 cells at fixed choices. Four repeats of 27,577 distinct scheduled actions gave 110,308 simulated returns. In 2,012 trials the retry cap was exhausted, yet all estimates were complete. The unit failure penalty was therefore untested. Table~\ref{tab:r6work} covers only nominal states.

The planned primary family was $D,T$. A separate secondary family comprised $G$, $J=H-H^\prime$, $B$, $Q$, $J-G/2$, $Y-W$, $Y^\prime-W$ and $I_P=D_{262144}-D_{16384}$. A majority claim required simultaneous positive lower limits for $G$ and $J-G/2$. Reversing the larger average contribution required simultaneous support for positive $Y-W$ and negative $Y^\prime-W$. The missing stratum precludes both families. Available strata have separate pointwise intervals. XXZ retains all $K=8$ contrasts with descriptive per-site estimates.

Post hoc checks use the same paired procedure and 100,000 draws in separate families. We resample old and new XXZ roots independently within depth (seeds 61261001 and 61261002, $K=3$ for changes in mean loss). We reuse one stream (61261003) for profile contrasts ($K=4$), per-spin advantages ($K=2$) and descriptive resource intervals ($K=1$). All contrasts within a panel share root indices. Deleting a profile gives each remaining profile weight $1/3$. Subgroups and other new intervals are exploratory.

\section{Single-processor measurements and model comparisons}\label{app:kingston}

\subsection{Kingston pilot}\label{app:pilot}

The Kingston budget allowed ten depth-two Ising chains (seed 20261207091) excluding exposed chains and reflections. On 7 December 2026 the compiler generated eight single-processor plans per chain. Frozen models used updated DIRECT/CUT summaries and zeroed link features. Each native CX, CZ or ECR counted once. Pilot DIRECT ($D_{\rm K}$) minimized summed gate errors plus readout error times mean observable weight. Ties favored lower native depth, modeled time, then ID. All 20 basis programs used 61 CZ gates each.

We used Qiskit 2.3.1, optimization level 3, SABRE routing (seed 71) and IBM Runtime client 0.50.0. SamplerV2 used explicit shots, initialization, $250\,\mu$s repetition delay and classified measurements without dynamical decoupling, twirling, requested mitigation or assignment correction. Server build and scheduling are unknown.

Each selected plan used 16,384 shots across settings. $F$ cut both boundary rotations into three- and five-site fragments with 36 signed products and two bases per fragment. $H$ cut one rotation on the full register with six terms and two bases. We paired flags and data by shot index. Within each plan and fragment we pooled identical native instruments with matching maps and flag conventions. For $F,H,D_{\rm K}$ the $144,12,2$ programs yielded $100,12,2$ classes per chain. Parities include all cut flags. We projected energy after summing signed products.

Ten shuffled jobs measured primary choices. An eleventh measured an additional choice of a separate DIRECT/CUT fit (M1). The 31 plan--chain pairs used 1,724 programs, 507,904 shots and 167 device seconds, yielding one estimate per pair. B3 and the task/context forest matched $F$ ten times. M1 matched nine and averaged $.016073$ loss. A retrospective fixed recipe matched nine. Only one chain had both fragment orientations measured. In a separate four-instance IBM Fez pilot, $F$ had higher mean loss than both physical controls.

\begin{table}[!htbp]
\centering\fontsize{8.5}{10.2}\selectfont\setlength{\tabcolsep}{2.25pt}
\caption{Kingston measurements. Gain is control loss minus $F$ loss. The two-sided intervals are marginal paired Student intervals. One-sided tests use nine degrees of freedom.}
\label{app:pilotresults}
\begin{tabular}{@{}lrrrr@{}}\toprule
Control & Mean loss & Gain & 95\% interval & \shortstack[r]{One-sided\\$p$}\\\midrule
$H$ & .02091548 & .00480679 & $[-.000245,.009858]$ & .029891\\
$D_{\rm K}$ & .01767997 & .00157127 & $[-.002630,.005773]$ & .209735\\\bottomrule
\end{tabular}
\end{table}

$F$ averaged $.01610870$ loss and won seven pairs against each control in Table~\ref{app:pilotresults}. The prespecified intersection--union test required both one-sided paired tests to reject nonpositive mean gain at level $.05$. Thus $p_{\rm joint}=\max(p_H,p_{D_{\rm K}})=.209735$. The approximation assumes independent pairs in a common device regime and is sensitive to drift and nonnormality. Removing two chains could reduce the mean gain over $D_{\rm K}$ to $-.0000334$.

\subsection{Calibration model E1}\label{app:calibration}

For a gate on subsystem $A$ of dimension $d$ and infidelity $r$, E1 follows the ideal gate by
$\rho\mapsto(1-\lambda)\rho+\lambda(I_A/d)\otimes\operatorname{Tr}_A\rho$, where $\lambda=d\min(r,d/(d+1))/(d-1)$. Unassigned gates act ideally. E1 propagates projection branches and resets, applies asymmetric readout confusion once and assumes independent assignments and shots conditional on the fixed law. It omits relaxation, uncharacterized preparation and reset errors, crosstalk, drift and service failures.

On pilot plans, 4,096 modeled returns per plan gave mean $D_{\rm K}-F$ of $.007228$ against $.001571$ observed. A separate 8,192-panel calculation survives only as a summary, with mean $.007239$ and central 95\% predictive range $[.004843,.009465]$. This range captures finite-count variation conditional on E1. The device law remains uncertain and the observed gain falls below the range. The shift in $D_{\rm K}-H$ from $.001064$ under E1 to $-.003236$ on hardware accounts arithmetically for $76.0\%$ of the gap in $D_{\rm K}-F$ using the first model estimate. The fraction depends on the intermediate rule and cannot identify a cause. Calibration transfer also arises in compilation with other endpoints \cite{vish}.

\subsection{Conditional bounds on 66 other chains}\label{app:e1}

For 66 other depth-two Ising instances (seed 20261218066), we used a fixed compilation target and a later calibration to model 16,384 shots per plan. Each chain-specific DIRECT plan ($D_{28}$) used 28 CZ gates per basis. Acquisition timed out without hardware pairs. For pooled parity vector $Z$ over $n$ shots we contracted $(\mathbb E[ZZ^\top]-\mathbb E[Z]\mathbb E[Z]^\top)/n$ with reconstruction coefficients, retaining shared-record covariance. Independent fragments use products of second moments.

Let the raw estimate have mean $\mu$ and variance $v$, the ideal value be $e\in[l,u]$, and $b(t)=(\sqrt{t^2+v}-t)/2$. Cauchy--Schwarz bounds expected excursions above $u$ and below $l$ by $b(u-\mu)$ and $b(\mu-l)$. Applying these corrections to the signed errors and using contraction under projection for the upper bound gives
\[
 \begin{gathered}
 \max\{0,\mu-e-b(u-\mu),e-\mu-b(\mu-l)\}\\
 \le s_r R_x(a)\le\\
 \min\{\sqrt{(\mu-e)^2+v},\max(e-l,u-e)\}.
 \end{gathered}
\]
We canceled identical plans before taking endpoints. The intermediate $W$ cancels from $H-F$ and enters the difference of contributions with coefficient $-2$. Table~\ref{app:e1table} gives each chain equal weight.

\begin{table*}[!tbp]
\centering\small\setlength{\tabcolsep}{6pt}
\caption{E1 bounds on expected normalized gains for the separate panel. Rows average over the indicated chains. The total follows direct subtraction after cancellation. Endpoints are rounded to six decimals and have no sampling coverage level.}
\label{app:e1table}
\begin{tabular}{@{}lrrr@{}}\toprule
$H$ to $F$ & Within mode & Mode change & Total\\\midrule
CUT to $D_{28}$ (45) & $[.001359,.002866]$ & $[.001484,.002813]$ & $[.003970,.004553]$\\
Different CUTs (19) & $[.003513,.004198]$ & $0$ & $[.003513,.004198]$\\
Same $D_{28}$ (2) & $0$ & $0$ & $0$\\\midrule
All (66) & $[.001938,.003163]$ & $[.001012,.001918]$ & $[.003718,.004313]$\\\bottomrule
\end{tabular}
\end{table*}

The 45 switches contributed $69.1$--$75.4\%$ of the panel gain across both steps. B3 always chose CUT, matching $F$ on the 19 chains where $H$ and $F$ chose different CUT plans. The within-minus-mode range $[.000020,.002151]$ included zero after 25 of 66 single deletions. Raising each CUT expected loss by approximately $.0000292$ increases the mode term by $45/66$ times that offset, removing the positive lower separation.

On 41 chains distinct identifiers tied for best CUT. Physical-identifier tie-breaking changed three $F$, 21 $W$ and 22 B3 identifiers, preserving contracts and E1 endpoints. Both rules resolved one cross-contract tie identically. Moments survived for 216 of 218 records. Two tied CUT plans on instance 58 retain only endpoints. These E1 bounds apply only to that calibration. No hardware data compare these 28 and 61 CZ implementations.

\subsection{Single-QPU gate teleportation feasibility}\label{app:teleport}

For ten depth-one MaxCut graphs we joined two four-site stars at their centers, adding $0\le i\le j\le3$ leaf edges on the respective sides. Angles were $R_{ZZ}(-\pi/5)$ and $R_X(\pi/4)$. Each route retained three plans. This offline TELEPORT screen modeled an on-chip Bell pair, two intermediate measurements and conditional corrections without an interprocessor link or device time.

The prospective rule minimized shot-weighted gate and measurement error with ties by two-qubit count, critical-path time and signature. The baseline TELEPORT model included idle relaxation, dephasing ($T_2\le2T_1$) and intermediate assignment errors before correction. We varied budgets (16,384 shots and three DIRECT-time budgets), delays $.3,.6,1.2\,\mu$s, assignment-error multipliers $.5,1,2$, CUT flags, ideal intermediate operations and calibration vintage. Projection bounds included $10^{-10}$ normalized padding on 7,200 plan records.

A robust TELEPORT win required a baseline gain over all six DIRECT/CUT plans above $.010$ edge and positive lower gains across four budgets at baseline, under adverse delay and assignment error and with the older calibration. Zero of ten graphs passed. We stopped the screen.

For a retrospective oracle minimizing expected loss, let $C_0$ denote prospective CUT and $[\ell_a,u_a]$ plan intervals in edges. Canceling the self-comparison bounds gain above by $\max(0,u_{C_0}-\min_{a\ne C_0}\ell_a)$. Baseline mean upper limits rounded upward were $.000051$ for three prospective plans and $.002742$ for all nine. The largest nine-plan bound across 800 graph--condition cells was $.006047$. Removing TELEPORT preserved both endpoints in every cell. These ceilings concern this local menu alone.

\section{Sequential service and matched~planner~controls}\label{app:sequential}

\paragraph{Catalog and clock.}
The 24 slots draw independently and uniformly from 12 fixed graphs. Four strata cross widths five and six with matching sizes $k_s=1,2$ between connected sides. The generator starts with one path on three sites and another on the remaining sites, closes each three-site path with probability $1/2$ and adds a random matching. It draws $\gamma,\beta$ independently in $[0.2,1.05)$ before duplicate checking (seed 20261128051) and keeps the first three isomorphism classes per stratum. Service comparisons condition on this catalog.

Each fully connected five-site module has one- and two-qubit error rates $0.0002$ and $0.002$, respectively, and readout error $0.003$. CUT divides 1,024 participations among 12 or 72 fragment settings. REMOTE reserves one communication site per module. One credit supplies 2,048 attempt rights, with a capacity of four credits. Initial balances under persistent scarcity, intermediate scarcity and abundance are one, two and four credits, respectively. Independent grants of $0,1,2,3$ credits after each debit have probabilities $(.75,.25,0,0)$, $(.3025,.495,.2025,0)$ and $(0,0,.5,.5)$ in those regimes. Unused rights expire after slot 24. Bell pairs cannot carry over.

\paragraph{Serial timing check.}
A 100\,ms slot with $512\times2\times4=4{,}096$ attempts allows $24.4140625\,\mu\mathrm{s}$ per attempt on average before other work. We bounded serial execution time for all 36 archived REMOTE plans from their operation counts and booked-service durations. Each attempt uses two $1\,\mu\mathrm{s}$ resets and a $2\,\mu\mathrm{s}$ link wait. Opening and closing each successful session together require five one-site gates, one two-site gate, two readouts and two messages, costing $0.05$, $0.30$, $1$ and $0.5\,\mu\mathrm{s}$ each, respectively.

The longest modeled schedule took $30.7456$\,ms, comprising preparation $4.096$\,ms, pair resets $8.192$\,ms, link waits $8.192$\,ms, gates $4.1216$\,ms, readout $5.120$\,ms and feed-forward $1.024$\,ms. Gates include 55 single-site and 14 two-site operations per trial plus two sessions. This modeled bound needs no parallelism, assumes no arrivals in idle time and gives no measured deadline guarantee.

\paragraph{Booked service.}
Booking charges $k_s$ credits at cap four. Each plan supplied 4,096 calibration and 8,192 held-out returns. In each scarcity regime 2,048 development episodes selected discounted inventory from five controls, with exact planning in the last four slots. Discounts were $0.97$ under intermediate and $0.995$ under persistent scarcity. We resampled 8,192 paired evaluation episodes 4,000 times, sharing jobs, grants and return indices across policies with separate balances. Conditional on catalog and return banks, the intermediate 95\% gain intervals for exact planning in edges were $[0.00076,0.00144]$ against greedy and $[-0.00012744,0.00012129]$ against discounted inventory. Greedy and exact planning tied under abundance and in a homogeneous intermediate check.

\paragraph{Settlement and retry menus.}
The contract comparison counts individual attempt rights. The first failed opening ends a trial. At cap $m$, a single opening succeeds on attempt $i\le m$ with probability $.55(.45)^{i-1}$ and exhausts the cap with probability $.45^m$. With $q_m=1-.45^m$ the expected attempts per trial are $(q_m/.55)\sum_{j=0}^{k_s-1}q_m^j$. Let $P_m(d,h,x)$ denote the probability of debit $d$, survival indicator $h$ and cut score $x$, with $x=0$ on failure. For independent resets at a fixed cap, total debit, survivor count $S$ and score sum $T$ have joint generating function
\[
 \left(\sum_{d,h,x}P_m(d,h,x)u^d v^h z^x\right)^{512}.
\]
Loss is $|T/S-\mu_r^\star|/s_r$ if $S>0$, and one otherwise. The additive objective in Eq.~\eqref{eq:bellman} needs the stage mean and the marginal debit law even if debit and score are correlated. The contract comparison integrates REMOTE in all four arms. Its intermediate booked cap-four baseline is $0.011530545$, compared with $0.011520886$ with the original booked-service calibration.

\paragraph{Why the optimum cannot worsen.}
Couple requests, grants and outcomes for identical actions. A settled controller can follow a booked policy using a virtual booked balance. Starting from equality, actual balance always covers the virtual balance. Each debit is at most the reservation, and equal grants and capacity clipping in Eq.~\eqref{eq:balance} preserve the order. Flexible caps retain cap four. With exogenous requests and grants, unchanged information and physics per action, and no penalty for extra balance, this emulation preserves loss. Optimizing over the larger policy class can therefore only lower or preserve expected loss, potentially at the cost of more attempts.

\begin{figure*}[!tbp]
\centering\includegraphics[width=.90\linewidth]{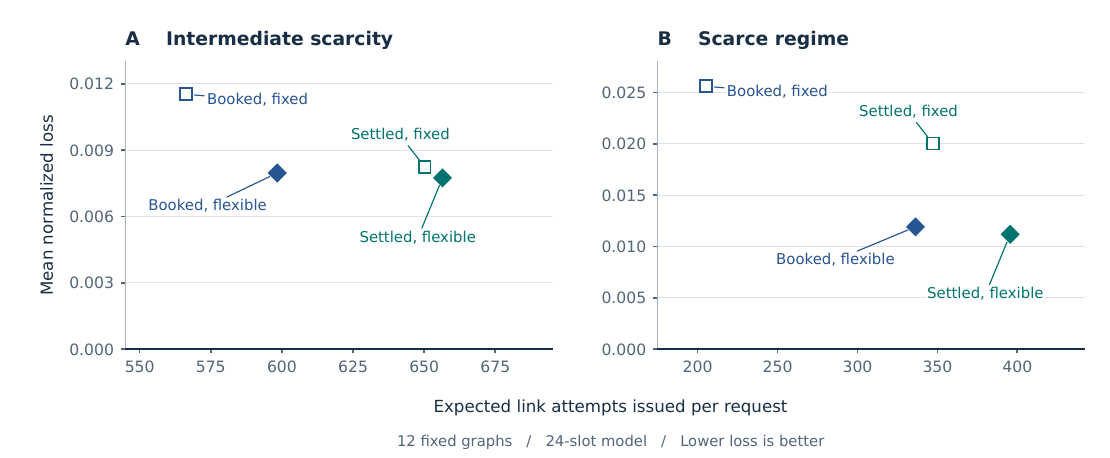}
\caption{Mean normalized loss and issued attempts per request under the same 24-slot model and 12 fixed graphs. Each point represents one policy evaluated under its own occupancy distribution. Fixed uses cap four. Flexible permits caps one, two and four. Panels use separate scales. These are integrated expectations without sampling intervals. The four policies do not provide an equal-use comparison.}
\label{fig:factorial}
\end{figure*}

\begin{table*}[!tbp]
\centering\small\setlength{\tabcolsep}{6pt}
\caption{Gain from exact online planning over the strongest matched conventional control. Positive values favor exact planning. The booking comparison uses paired episodes. The contract comparison propagates settled policies with flexible caps, substituting held-out DIRECT and CUT costs in the sensitivity rows.}
\label{app:planners}
\begin{tabular}{@{}llrrr@{}}\toprule
Study and inputs & Regime & Normalized gain & Relative gain (\%) & Gain (edges)\\\midrule
Booked, episodes & Intermediate & $-8.1162\times10^{-6}$ & $-.07070$ & $-8.6740\times10^{-7}$\\
Booked, episodes & Scarce & $4.7034\times10^{-5}$ & $.18639$ & $3.4850\times10^{-4}$\\\midrule
Settled, calibration & Intermediate & $1.7756\times10^{-8}$ & .000229 & $2.7343\times10^{-7}$\\
Settled, held out & Intermediate & $1.4472\times10^{-8}$ & .000187 & $2.4896\times10^{-7}$\\
Settled, calibration & Scarce & $1.5196\times10^{-6}$ & .01359 & $9.6120\times10^{-6}$\\
Settled, held out & Scarce & $1.4873\times10^{-6}$ & .01330 & $9.3688\times10^{-6}$\\\bottomrule
\end{tabular}
\end{table*}

Figure~\ref{fig:factorial} holds the planner fixed. Table~\ref{app:planners} holds the contract and caps fixed. With flexible caps, controls used four-slot rolling planning, discounted inventory or integer-rounded mean debit for planning only. All checked full reservations against actual balances. Calibration selected discounted inventory at $0.97$ for intermediate scarcity and rounded debit for persistent scarcity. Held-out checks retained these choices. Section~\ref{app:diagnostics} reports resource use.

\Needspace{5\baselineskip}
\section{What the controller can observe}\label{app:marks}

\paragraph{Replaying smaller caps.}
When caps only censor stationary attempts, a cap-four trajectory identifies smaller-cap prefixes. Keep the successful word if every opening meets the smaller cap. Otherwise debit through the first exhausted opening and abort. Independent resets and predictable caps allow induction over trials for controllers seeing only censored observations. All 24 graph and smaller-cap cases matched direct modeled laws. A cap-dependent change in calibration or dynamics can invalidate this argument.

\paragraph{Bell fidelity and observable error.}
Consider general Bell-diagonal weights $w_{ab}$ on $(I\otimes X^aZ^b)|\Phi^+\rangle$. Take an ideal local implementation of a grouped remote controlled operation, with successful delivery and no wait noise. Starting from $|++\rangle$, apply $R_{ZZ}(\varphi)$ remotely and $R_X(2\beta)$ on both sites. Fault $a$ reverses the rotation sign and $b$ adds a control phase. The mixed Pauli terms carry factor $(-1)^a[1+(-1)^b]/2$. Thus the probability of a cut is
\[
 \tfrac12[1-\sin(4\beta)\sin(\varphi)(w_{00}-w_{10})].
\]
Fidelity $w_{00}$ alone leaves this probability undetermined. Even $w_{00}-w_{10}$ can be insufficient for a path with a local and a remote edge sharing the control. With the same angles, shifting mass $d\le w_{11}$ from $w_{11}$ to $w_{01}$ preserves the difference but changes total expected cut by $-d\cos(2\beta)\sin(2\beta)\sin\varphi(1-\cos\varphi)$. This example describes sensitivity of the observable, without establishing a change of preferred hardware plan.

\paragraph{A random denominator.}
For two mandatory trials, caps one and two succeed with probabilities $1/2$ and $3/4$. Each success returns a fair binary score. Choose cap one first, then cap two only if the first score was zero. Three rights suffice. Assign zero on total failure. First-trial failure, zero and one contribute $1/8$, $3/64$ and $7/32$ to the mean after weighting by their respective probabilities. The probability of a return is $3/4$, so its conditional mean is $(25/64)/(3/4)=25/48$ despite a survivor mean of $1/2$ at either cap. Even when $H_i(X_i-\mu_{m_i})$ has conditional mean zero at each predictable cap $m_i$, dividing the sum by the realized survivor count can introduce bias. A sequential interval requires an appropriate estimand and assumptions \cite{howard}.

\section{Bounds on within-request~adaptation}\label{app:bounds}

\paragraph{Policies and information.}
The 12 equally weighted graphs each require $N=512$ trials with $b_r=\lfloor k_sNa\rfloor$ initial rights for $a=1.25,2.5,4$ under scarce, intermediate and abundant service. With $v$ trials left, cap $m$ requires $k_s(m+v-1)$ rights to allow cap one later. The terminal model admits only REMOTE and values unused rights at zero. Policies use known outcome laws and the ideal target, conditioning all information gains on these assumptions.

Policy A fixes one cap. A+ predetermines how often to use each cap. B can respond to past caps, debits and survival. C can also use successful scores. The random denominator of the final estimate makes this distinction relevant even when all caps have the same mean score among survivors (Section~\ref{app:marks}).

\begin{figure*}[!tbp]
\centering\includegraphics[width=.86\linewidth]{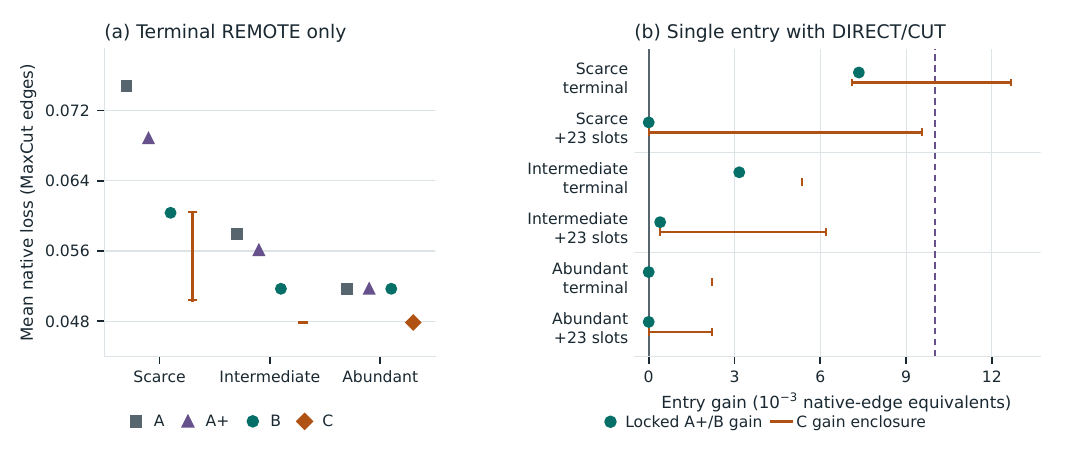}
\caption{Within-request feedback for 12 fixed graphs. Left, terminal REMOTE error in expected MaxCut edges. Right, gain at a single entry with DIRECT and CUT available when feasible. Positive gains favor expanding the menu. The dashed line marks $.010$ edge. Orange segments bound policy C, with a diamond for its known abundant optimum. The bounds include numerical integration error.}
\label{fig:adaptation}
\end{figure*}

\paragraph{Achieved loss.}
For B, couple each successful score by shared quantile to a proxy with a common law for its graph. Resource histories and B's choices are unchanged. If $\eta_r$ bounds conditional mean absolute score discrepancy at every successful debit and cap, averaging over any positive survivor count changes expected absolute error by at most $\eta_r$. Failure costs agree. Proxy optimization thus incurs at most $2\eta_r$ regret. We corrected the integrated proxy value with the mean paired loss difference over 32,768 numerical requests per binding graph and regime at fixed B.

At the scarce terminal balance, A, achieved A+ and achieved B lost $0.07482102$, $0.06884385$ and $0.06034926$ edges, respectively (Figure~\ref{fig:adaptation}). The A-to-B reduction was 19.03\% after graph-wise normalization and 19.34\% as a ratio of native means.

\paragraph{Upper bound on the value of scores.}
Let $V_{r,\lambda}$ minimize expected terminal error in edges plus price $\lambda\geq0$ per attempt under relaxed admission. Feasible policies issue at most $b_r$ attempts, so $V_{r,\lambda}-\lambda b_r$ bounds optimal C loss below. We deducted $5\times10^{-10}$ edge for numerical error, maximized over recorded prices per graph and averaged bounds. Subtracting this from a feasible B upper endpoint bounds the gain from optimal B to optimal C. The exact scarce C optimum remains unknown.

\begin{table}[!htbp]
\centering\small\setlength{\tabcolsep}{3pt}
\caption{Upper bounds in expected edges on the gain from score feedback under scarce terminal REMOTE service. Entries round upward.}
\label{app:dual}
\begin{tabular}{@{}lrr@{}}\toprule
B error allocation & Initial prices & Refined prices\\\midrule
Original 36 cells & .01047963 & .01042778\\
Supplementary six means & .01004322 & .00999137\\\bottomrule
\end{tabular}
\end{table}

After inspecting zero and $2^j$ for $j=-22,\ldots,-11$, we added 12 prices per graph in the bracket around its best price. Two Bernstein calculations allocate $0.01$ each across 36 cells or six means. Only the supplementary allocation with post-inspection refinement bounds gain below $0.010$ edge (Table~\ref{app:dual}), by less than $0.000009$ edge. This assumes archived laws and policy, independent uniform 53-bit draws and binary64 round-to-nearest arithmetic. No hardware guarantee follows.

\paragraph{Verification.}
The portable check verifies canonical coefficients against stored laws and recomputes numerical allowances. The strict check requires historical coefficient bytes. Both matched on macOS arm64. In the archived Linux x86-64 audit, portable checks passed while two cap-four expected debits differed by one binary64 step in opposite directions. The full archive includes the derivation and checks.

\paragraph{One decision with continuation.}
In the mixed menu of Section~\ref{sec:adaptresults}, we added fixed A+ and B policies to the feasible plans. With continuation, we charged each choice its immediate expected normalized loss plus the expected cost of the next 23 requests under flexible settlement. At intermediate scarcity the gain was $0.000400$ native-edge equivalents. With continuation, upper bounds on gains from adding score feedback to the original menu were $0.009569$ at the scarce balance and $0.006207$ at the intermediate balance.

\Needspace{8\baselineskip}
\section{Plan ranking and attribution}\label{app:ranking}

\subsection{Original score and fitted rules}\label{app:proxy}

In score $S$, let $r$ be the sum of absolute observable coefficients divided by the public range width, $\bar w$ mean Pauli support, $n_i$ counts of planned $i$-qubit gates ($i=1,2$), $p_i$ their error parameters and $e$ assignment error. Then
\[
 \begin{aligned}
 S&=r(1-\exp[-\max(0,z)])+\sqrt{2/\pi}\,rg/\sqrt n+f,\\
 z&=p_1n_1+p_2n_2+e\bar w+z_{\rm link}.
 \end{aligned}
\]
Here $n=P$ for DIRECT and CUT and $P/2$ for REMOTE. The factor $g$ equals $\max(1,\sum_j|c_j|)$ for CUT and one otherwise. Only REMOTE has nonzero link terms. Let $k$ count packets, $a$ grouped control-pair packets and $c$ packet-local CX operations ($2k+a$ for ordinary packets, the opening count for general sessions). With classical bit error $b$, mean wait $t$ and coherence time $T_2$ in microseconds,
\[
 \begin{aligned}
 z_{\rm link}&=p_2c+p_1(5k+a)+2k(e+b)\\
 &\quad+k\max\{0,1-(4F_{\rm link}-1)/3\}+t/T_2,\\
 f&=1-q^k .
 \end{aligned}
\]
With $q=1-(1-p)^m$, the mean attempt count is $(q/p)\sum_{i=0}^{k-1}q^i$. Each attempt adds the generation time and two resets. Exact ties in $S$ favor shorter modeled time, then smaller plan identifier.

\paragraph{Calibration.}
Ridge rule $H$ minimizes $b_0+\sum_j\beta_j(x_j-\bar x_j)/s_j$. Its 50 features include family, mode, context, observable scale and support, error rates, operation counts, wait, packet count, $\log(1+\text{quasiprobability overhead})$ and $\log(1+S)$. Standardization uses unweighted training means and population standard deviations (one for constants). Weighted least squares with an $\ell_2$ penalty on slopes gives unclipped predictions. Weights split equally by family, root, state, then plan. Development exposed eight further roots (Section~\ref{sec:model}).

Targets average projected losses on returns 0--3 with unit failure cost. Four validation folds each held out six roots, scoring selected plans on returns 4--7. Score $S$ and ridge penalties $.01,1,100$ gave losses $.0192260,.0167262,.0249603,.0211911$, selecting $.01$. The 192-tree forest $F$ uses all 272 features per split \cite{randomforest}, including 92 menu summaries and 49 inherited circuit descriptors. The classifier samples from 200 features by the square-root rule. The label is the mode whose regressor-selected plan minimizes loss on returns 4--7. Training weights follow $w(g_2+0.1\tau)$ for state mass $w$, gap $g_2$ and normalized tolerance $\tau$. Both forests chose minimum leaf size 2 from $\{2,4,8\}$. Label and probability ties favor DIRECT, CUT, REMOTE in order. Exact ties in full-precision ridge or forest scores favor the lowest plan ID. DIRECT+REMOTE and DIRECT+CUT refits chose minima 4 and 8, respectively.

\subsection{Paired substitutions}\label{app:paths}

Replaying the original model on ordered MAIN-144 features recovered all 35,888 plan forecasts, 2,304 classifier probability vectors and eight rules' choices exactly. We scored full menus before restricting modes or joining outcomes. The first state by ID with distinct $H,W,F$ was a depth-one eight-edge graph at $P=16{,}384$. Of 18 candidates, four were DIRECT, six CUT and eight REMOTE. $H$ and $W$ chose REMOTE (losses $.044597$ and $.018504$). $F$ and $Y$ chose different CUT plans ($.009824$ and $.010315$).

Write policy symbols for paired losses. For $C=H,H^\prime$ take $V=Y,Y^\prime$, respectively. $W$ minimizes the forest score in the mode shared by $H$ and $H^\prime$. In the mode of $F$, $Y$ minimizes the ridge prediction and $Y^\prime$ uses $S$ for REMOTE, otherwise $Y$. Thus
\[
\begin{aligned}
 U_1 &= C-W,& M_2&=W-F,\\
 M_1 &= C-V,& U_2&=V-F,\\
 U_1+M_2&=M_1+U_2=C-F .
\end{aligned}
\]
Order dependence is $U_1-U_2$. Averaging over orders gives $\bar U-\bar M=V-W$ in each state and under common resampling weights. Neither path uses B3.

The first retrospective family $(U_1,M_2,U_1-M_2)$ for $H$ used 50,000 paired stratified root draws (seed 2026121905, tails $.05/6$). Figure~\ref{fig:paths} instead uses the same pointwise convention for all eight displayed terms (50,000 draws, seed 20261225, tails $.025$). For $H$ and $H^\prime$, respectively, $U_1-U_2$ was $.001839$ $[.001326,.002392]$ and $-.000065$ $[-.000219,.000138]$. These intervals describe a comparison chosen after inspection.

Mean losses were $.010789$ for $W$, $.012715$ for $Y$ and $.010803$ for $H^\prime$. Changing mode first gave $H-Y=.002218$. The 810 mode disagreements contributed $.002486$ to the overall gain, including $.002108$ from reranking first. Table~\ref{app:historicmoves} also applies to $H^\prime$, which preserves every mode of $H$.

\begin{table}[!htbp]
\centering\fontsize{8.5}{10}\selectfont\setlength{\tabcolsep}{3pt}
\caption{MAIN-144 mode changes from $H$ to $F$. Each row covers 288 states on 72 roots. D, C and R denote DIRECT, CUT and REMOTE. The columns omit unchanged modes.}
\label{app:historicmoves}
\begin{tabular}{@{}lrrrrrr@{}}\toprule
Profile & D$\to$C & D$\to$R & C$\to$D & C$\to$R & R$\to$D & R$\to$C\\\midrule
\multicolumn{7}{@{}l}{MaxCut}\\
Full width & 118 & 28 & 4 & 10 & 4 & 58\\
Good link & 0 & 6 & 0 & 20 & 0 & 54\\
High quality & 0 & 0 & 0 & 12 & 0 & 66\\
Weaker link & 0 & 0 & 0 & 0 & 4 & 118\\\midrule
\multicolumn{7}{@{}l}{Ising}\\
Full width & 12 & 0 & 0 & 0 & 0 & 0\\
Good link & 0 & 0 & 0 & 22 & 0 & 56\\
High quality & 0 & 0 & 0 & 20 & 0 & 80\\
Weaker link & 0 & 0 & 0 & 0 & 0 & 118\\\bottomrule
\end{tabular}
\end{table}

The weaker-link profile supplied $52.69\%$ of $H-F$. Its omission left a gain of $.002853$. In a separate refit, $97.06\%$ of the gain over DIRECT+CUT came from the 72 roots without joint CUT, precisely the depth-two roots. Against a matched CUT+REMOTE refit the estimated increment from allowing DIRECT was $.0000072$ with nominal interval $[-.00016030,.00019450]$. The incremental value of DIRECT remains unresolved for this population.

\subsection{Replacing the REMOTE ranking rule}\label{app:remote}

$H^\prime$ preserved all 1,200 DIRECT and CUT choices of $H$. The 1,104 REMOTE states spanned 106 roots and supplied $97.11\%$ of $H-W$, counting signed contributions. In those states $H,H^\prime,W$ selected mean packet counts of $14.79,5.64,6.22$. The standardized Ridge slopes on $\log(1+S)$, wait and packet count were $-.12573509,-.00615385,+.00530264$. Correlations among these predictors preclude a causal interpretation of individual slopes.

On MAIN-144 this retrospective substitution recovered $91.32\%$ of the original gain $H-F$ and $99.66\%$ of $H-W$. Within the REMOTE group, $W$ increased loss by $.000220$ relative to $H^\prime$. The pooled difference had the opposite sign (Table~\ref{app:family}). The exploratory family used 50,000 common whole-root draws within strata (seed 2026121906, tails $.05/8$). The residual $H^\prime-F$ was positive on 88 roots and exceeded the original practical margin on 29.

\begin{table}[!htbp]
\centering\fontsize{8.5}{10.2}\selectfont\setlength{\tabcolsep}{2.25pt}
\caption{MAIN-144 exploratory family of four contrasts in $10^{-3}$ normalized units. Each deletion omits one root and restores the original stratum weights.}
\label{app:family}
\begin{tabular}{@{}lrrr@{}}\toprule
Contrast & Mean & Simultaneous interval & Delete one root\\\midrule
$H-H^\prime$ & 4.13032 & $[3.07084,5.42292]$ & $[3.86057,4.18539]$\\
$H^\prime-W$ & .01418 & $[-.12297,.14527]$ & $[-.00201,.03618]$\\
$H^\prime-F$ & .39263 & $[.00539,.79418]$ & $[.33286,.43715]$\\
$Y^\prime-F$ & .07904 & $[-.10282,.24529]$ & $[.06183,.11335]$\\\bottomrule
\end{tabular}
\end{table}

\paragraph{Participation budget.}
Both budgets used the same 144 roots with eight states each. Mean $H^\prime-F$ rose from $.00001185$ at $P=16{,}384$ to $.00077342$ at $P=262{,}144$. Section~\ref{sec:main} pairs budgets in 50,000 stratified whole-root draws (seed 20261226, tails $.025$). The exploratory interval omits hypothesis selection and concerns relative gain across budgets, leaving individual budget effects open.

\paragraph{Sensitivity.}
For $H^\prime-F$, a separate family of nine contrasts gave $[-.00002964,.00084808]$ (seed 2026121905, tails $.05/18$). It comprised $H-Y$, $Y-F$, the ranking difference $U_1-U_2$ for $H$, the two order-averaged contributions for $H$ and their difference, B3 minus $F$, and $H^\prime-F$ before and after subtracting the root-specific margin. The last adjusted mean was $-.001135$ $[-.001577,-.000666]$. With a common seed the four-contrast interval still barely excludes zero for the unadjusted residual and the nine-contrast interval includes it. Neither family establishes independent superiority or equivalence.

In the historical MAIN-144 check, recomputing $S$ in vectorized arithmetic changed 26 $H^\prime$ choices on macOS and 22 on Linux. Restoring the original scalar operation order preserved every MAIN-144 choice, with maximum Linux score difference $2.22\times10^{-16}$. We used full precision and exact ties throughout.

\section{Tail diagnostics and resource~accounting}\label{app:diagnostics}

\paragraph{Tail inference.}
For each test (Section~\ref{app:stat}), 30,000 paired bootstrap draws resampled $n_h$ whole roots with replacement within stratum $h$, retaining all states and repeats. Each draw recomputed policy cutoffs, fractional mass at each 5\% boundary and relative gain. We scaled deviations by $\sqrt{n_h/(n_h-1)}$ at the common stratum size. The basic intervals in Table~\ref{app:tails} subtract their $1-0.05/12$ and $0.05/12$ quantiles from the observed point, adjusting six contrasts per test.

\begin{table*}[!tbp]
\centering\small\setlength{\tabcolsep}{6pt}
\caption{Tail estimates and approximate simultaneous 95\% intervals within each historical test. Positive differences favor full risk. $C_m,C_c,C_f$ are the mean-only, coarse-risk and full-risk tail means in tolerance units. The last two rows measure the remaining allowance for increases in mean loss and violation probability.}
\label{app:tails}
\begin{tabular}{@{}lrr@{}}\toprule
Endpoint & V10 (512 roots) & V11 (384 roots)\\\midrule
$C_m-C_f$ & $-.06594\ [-.14921,.04662]$ & $.00826\ [-.04681,.07727]$\\
$100(1-C_f/C_m)$ (\%) & $-3.304\ [-7.512,2.650]$ & $.507\ [-2.980,4.750]$\\
$.9C_m-C_f$ & $-.26555\ [-.37254,-.13642]$ & $-.15461\ [-.21845,-.07971]$\\
$C_c-C_f$ & $-.02433\ [-.08486,.07692]$ & $.00590\ [-.04907,.07398]$\\
Mean allowance ($10^{-3}$ units of $L$) & $.266\ [.095,.470]$ & $.566\ [.462,.714]$\\
Violation allowance (percentage points) & $.487\ [-.199,1.327]$ & $1.326\ [.745,2.070]$\\\bottomrule
\end{tabular}
\end{table*}

Absolute success required lower limits above $0.05$ for both $C_m-C_f$ and $C_c-C_f$. The 10\% test compared $0.9C_m-C_f$ with zero. Adding $0.05\,\mathbb E[e_r]$ and $0.01$ to mean-only minus full-risk differences gives the mean and violation allowances. Violations are $Z>1$ or failure. Both V11 allowance intervals were positive. The V10 violation interval included zero.

\begin{figure*}[!tbp]
\centering\includegraphics[width=.90\linewidth]{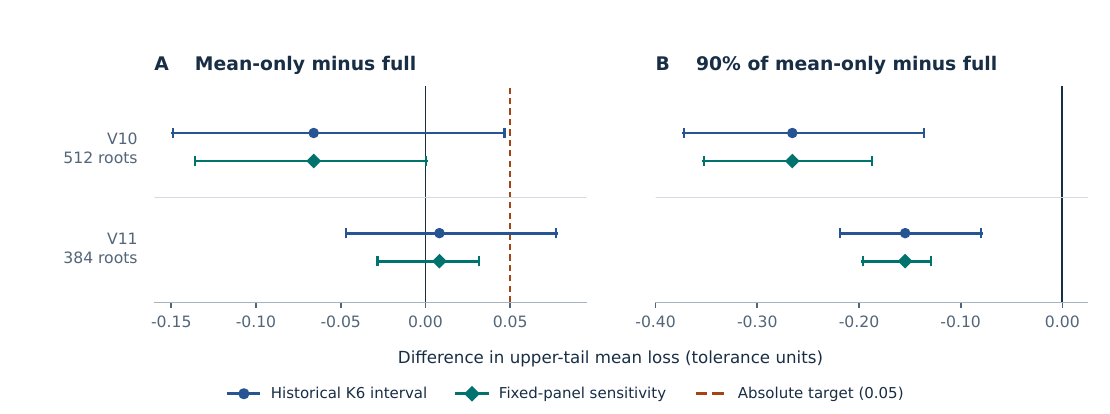}
\caption{Policy-specific upper-tail comparisons. Panel A shows the absolute gain over mean-only selection. Panel B subtracts the 10\% target from that gain. Positive values favor full risk. Each historical interval uses the six-endpoint adjustment in Table~\ref{app:tails}. The fixed-panel ranges show retrospective sensitivity to sampling without replacement.}
\label{fig:risk}
\end{figure*}

\paragraph{Decisions and shared measurements.}
We matched eight physical episode and logical return keys per state by repeat for mean-only and full risk. In V10 controllers changed in 611 of 2,048 states, including 19 mode changes. All changed states differed in episode keys. Missing base-plan signatures preclude counting base-plan changes.

V11 preserved the controller in 1,126 of 1,536 states, with identical physical and logical keys and estimates for all 9,008 pairs. Of 410 within-mode changes, 301 changed base-plan signature and episode keys. In 72 DIRECT states the signature held, yet all 576 pairs differed in episode key, modeled time and native CX. In 37 REMOTE states, all 296 pairs reused measurements, episode keys and work but produced distinct decoded returns and estimates. All 36,864 records across three policies matched the return ledger.

Over the 410 changes, eight-repeat mean $(Z-1)_+$ fell in 114 states, rose in 83 and tied in 213. This cutoff is fixed at one. Equation~\eqref{eq:cvar} uses policy-specific cutoffs.

\paragraph{Root influence and sampling sensitivity.}
V11 depth-two MaxCut root 130 accounted for 59.9\% and 59.7\% of within-stratum centered squared influence against mean-only and coarse risk, respectively. Redistributing its weight within stratum raised $C_m-C_f$ from $0.00826$ to $0.02737$. No single-root deletion in either test reversed an absolute gain's sign or raised it to $0.05$. Deletions are descriptive.

For sensitivity to sampling without replacement \cite{mashreghi}, we held returns fixed and duplicated all V10 roots or 32 randomly chosen V11 roots per stratum. Each test used 30,000 draws without replacement from these labeled slots. For $C_m-C_f$ the ranges were $[-0.13590,0.00056]$ in V10 and $[-0.02830,0.03143]$ in V11 (Figure~\ref{fig:risk}). Both coarse-risk comparisons also included zero.

With fresh returns, only the between-root variance should contract. For the paired differences of $20(Z-q)_+$ at the respective policy cutoffs $q$, a first-order estimate is
\[
 \sum_h\frac{(1-f_h)s_h^2+f_hv_h}{16n_h}.
\]
Here $f_h$ is the sampling fraction, $s_h^2$ the variance of root means and $v_h$ the mean within-root variance of eight repeat blocks divided by eight. Each block retains all four states and the paired policies. Standard errors against mean-only selection were $0.02740$ and $0.01544$. Concentrated influence limits this approximation.

\paragraph{Resource counters.}
Forced CUT means DIRECT cannot fit and the balance blocks REMOTE despite its lower immediate loss. At intermediate scarcity the booked and settled rates were $3.937\%$ and $0.558\%$ at cap four, then $0.058\%$ and $0.009\%$ with flexible caps. Of $862.87$ rights released per request under flexible settlement, $604.35$ survived the grant and capacity limit. Caps also change survival and scores, so these counters cannot isolate the gain from improved access.

\section{Diagnostics for the~new~simulation}\label{app:r6results}

Tables~\ref{tab:r6switch} and \ref{tab:r6dis} locate disagreements underlying Table~\ref{tab:r6means}. A root can contribute in multiple profiles. On depth-two XXZ, $H^\prime$ always chose CUT and $F$ REMOTE at Full width. Their modes agreed elsewhere despite some differing plans. The analysis reports shared actions, signs and the effects of omitting individual roots or profiles.

\begin{table*}[!tbp]
\centering\scriptsize
\setlength{\tabcolsep}{4.1pt}
\caption{Mode changes from $H^\prime$ to $F$ by execution profile. $H$ has the same initial modes. D, C and R denote DIRECT, CUT and REMOTE. Each cell in the six transition columns counts states. The last two columns give states / distinct roots for different modes and for different physical plans. Each row covers 256 states on 64 roots.}
\label{tab:r6switch}
\begin{tabular}{@{}llrrrrrrrr@{}}\toprule
Stratum & Profile & D to C & D to R & C to D & C to R & R to D & R to C & Any mode & Any plan\\\midrule
MaxCut 2 & Full width & $88$ & $42$ & $10$ & $16$ & $2$ & $4$ & $162$/$47$ & $213$/$58$\\
 & Good link & 0 & $10$ & 0 & 0 & 0 & 0 & $10$/$5$ & $182$/$51$\\
 & High quality & 0 & 0 & 0 & 0 & 0 & 0 & $0$/$0$ & $169$/$46$\\
 & Weaker link & 0 & 0 & 0 & 0 & 0 & 0 & $0$/$0$ & $148$/$41$\\
\midrule
Ising 1 & Full width & $4$ & 0 & 0 & 0 & 0 & 0 & $4$/$1$ & $246$/$63$\\
 & Good link & 0 & 0 & 0 & $28$ & 0 & 0 & $28$/$12$ & $218$/$59$\\
 & High quality & 0 & 0 & 0 & $40$ & 0 & 0 & $40$/$14$ & $238$/$61$\\
 & Weaker link & 0 & 0 & 0 & 0 & 0 & $8$ & $8$/$4$ & $240$/$64$\\
\midrule
Ising 2 & Full width & 0 & 0 & 0 & 0 & 0 & 0 & $0$/$0$ & $238$/$63$\\
 & Good link & 0 & 0 & 0 & 0 & 0 & $106$ & $106$/$38$ & $206$/$60$\\
 & High quality & 0 & 0 & 0 & 0 & 0 & $132$ & $132$/$41$ & $194$/$56$\\
 & Weaker link & 0 & 0 & 0 & 0 & 0 & $164$ & $164$/$44$ & $216$/$57$\\
\midrule
XXZ 1 & Full width & 0 & $24$ & $6$ & $140$ & 0 & 0 & $170$/$44$ & $192$/$52$\\
 & Good link & 0 & 0 & 0 & 0 & 0 & 0 & $0$/$0$ & $170$/$43$\\
 & High quality & 0 & 0 & 0 & 0 & 0 & 0 & $0$/$0$ & $88$/$41$\\
 & Weaker link & 0 & 0 & 0 & 0 & 0 & 0 & $0$/$0$ & $164$/$41$\\
\midrule
XXZ 2 & Full width & 0 & 0 & 0 & $256$ & 0 & 0 & $256$/$64$ & $256$/$64$\\
 & Good link & 0 & 0 & 0 & 0 & 0 & 0 & $0$/$0$ & $196$/$49$\\
 & High quality & 0 & 0 & 0 & 0 & 0 & 0 & $0$/$0$ & $72$/$38$\\
 & Weaker link & 0 & 0 & 0 & 0 & 0 & 0 & $0$/$0$ & $196$/$49$\\
\bottomrule\end{tabular}
\end{table*}
\begin{table*}[!tbp]
\centering\footnotesize
\setlength{\tabcolsep}{3.4pt}
\caption{XXZ physical disagreements as states / distinct roots for each contrast in Table~\ref{tab:r6x}. Each profile at each depth and budget covers 128 states and 64 roots. Subscripts L and H denote the low and high participation budgets.}
\label{tab:r6dis}
\begin{tabular}{@{}llrrrrrrrr@{}}\toprule
Depth & Profile & $G_L$ & $D_L$ & $B_L$ & $Q_L$ & $G_H$ & $D_H$ & $B_H$ & $Q_H$\\\midrule
1 & Full width & $98$/$50$ & $98$/$50$ & $82$/$41$ & $53$/$32$ & $94$/$48$ & $94$/$48$ & $88$/$44$ & $47$/$28$\\
 & Good link & $128$/$64$ & $86$/$43$ & $22$/$11$ & $102$/$51$ & $128$/$64$ & $84$/$42$ & $24$/$12$ & $104$/$52$\\
 & High quality & $128$/$64$ & $82$/$41$ & $10$/$5$ & $92$/$46$ & $128$/$64$ & $6$/$3$ & $20$/$10$ & $24$/$12$\\
 & Weaker link & $46$/$23$ & $82$/$41$ & $26$/$13$ & $106$/$53$ & $46$/$23$ & $82$/$41$ & $34$/$17$ & $108$/$54$\\
\midrule
2 & Full width & $128$/$64$ & $128$/$64$ & $0$/$0$ & $128$/$64$ & $128$/$64$ & $128$/$64$ & $0$/$0$ & $128$/$64$\\
 & Good link & $128$/$64$ & $98$/$49$ & $0$/$0$ & $98$/$49$ & $128$/$64$ & $98$/$49$ & $0$/$0$ & $98$/$49$\\
 & High quality & $128$/$64$ & $72$/$38$ & $0$/$0$ & $72$/$38$ & $128$/$64$ & $0$/$0$ & $0$/$0$ & $0$/$0$\\
 & Weaker link & $128$/$64$ & $98$/$49$ & $0$/$0$ & $98$/$49$ & $128$/$64$ & $98$/$49$ & $0$/$0$ & $98$/$49$\\
\bottomrule\end{tabular}
\end{table*}

\paragraph{Gain prediction.}
For selected plans, the forest forecast for the other rule minus that for $F$ is nonnegative by minimization. We also compare $H^\prime$ with one prespecified plan per other feasible mode, using ridge for DIRECT and CUT and the physical score for REMOTE. All base states supplied two alternatives, each receiving half the state weight. A state without alternatives would supply no contrast. Signed forecasts divided by root allowances use bins with boundaries $-2,-1,-0.5,0,0.5,1,2$, including finite left endpoints. We separate identical plans.

\begin{figure*}[!tbp]
\centering
\includegraphics[width=.81\textwidth]{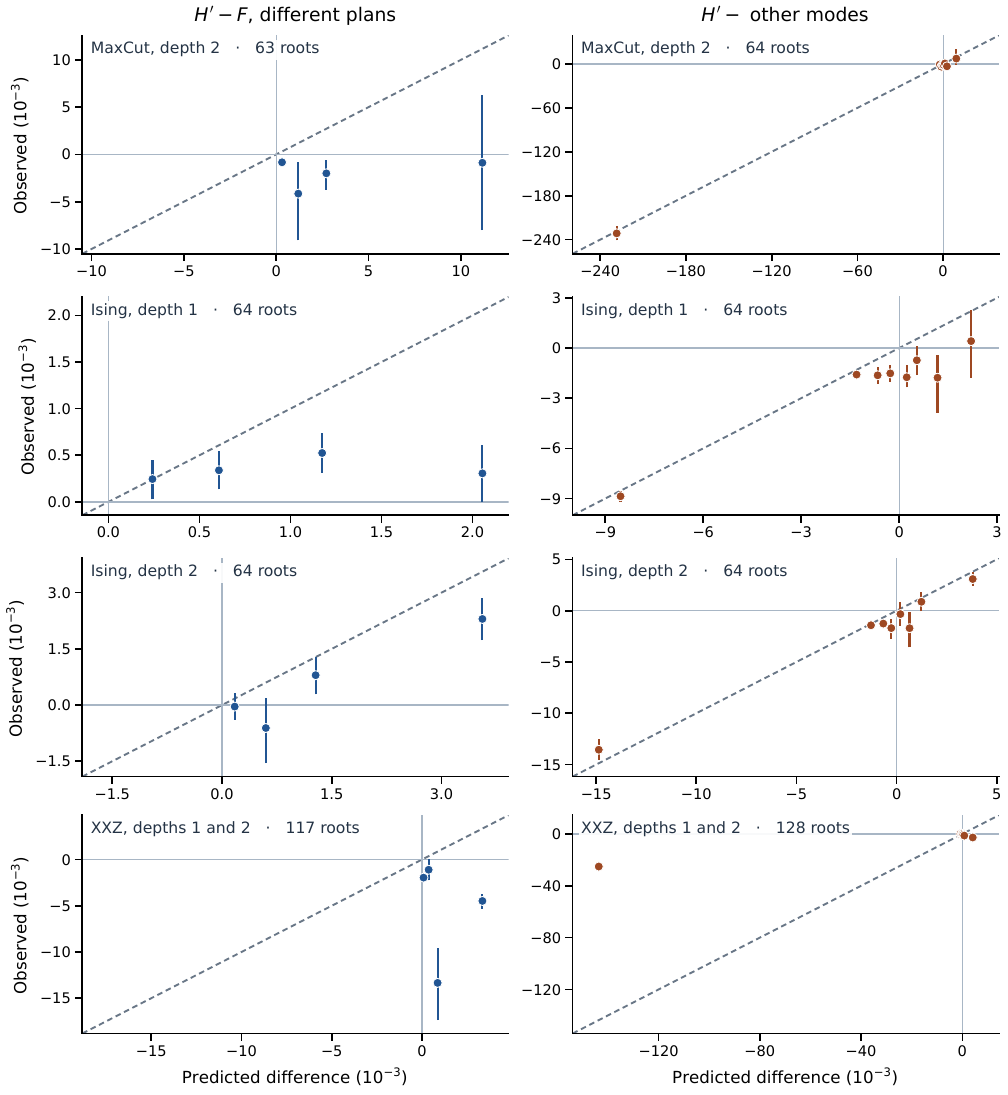}
\caption{Mean forecast and observed loss difference in the prespecified bins, from the retained MAIN strata separately and the pooled XXZ panel. The left column conditions on distinct plan choices by $H^\prime$ and $F$. The right column uses independently specified alternatives to $H^\prime$. Diagonals indicate agreement. Intervals resample entire roots and are pointwise. The regenerated tables retain empty bins and identical-plan subsets.}
\label{fig:r6calibration}
\end{figure*}

Tables~\ref{tab:r6cal} and \ref{tab:r6alt} report weighted diagnostics. Figure~\ref{fig:r6calibration} compares forecasts and outcomes by bin. We record bin counts, estimable slopes and intercepts, signs and disagreements. The training constant averages loss of $H^\prime$ minus mean loss across other mode representatives over training states using returns 4--7, also used for validation and mode labels. Regressor targets use returns 0--3. Calibration and feature checks use 10,000 paired root draws conditional on fitted models, so percentile endpoints can differ from the 100,000-draw results in Table~\ref{tab:r6components}. Two-return contrasts assess sign stability.

\begin{table*}[!tbp]
\centering\scriptsize
\setlength{\tabcolsep}{2.6pt}
\caption{Gain forecasts. All states, both budgets. The first three pairs compare each rule with $F$. Alt. compares $H^\prime$ with the representatives of the other modes. Bias is forecast minus observed with a pointwise 95\% root interval. Split is the mean absolute difference between the two half-sample contrasts. All values except slope are multiplied by $10^3$. A dash indicates an undefined estimate.}
\label{tab:r6cal}
\begin{tabular}{@{}llrrrrrrrr@{}}\toprule
Panel & Pair & Forecast & Observed & Bias [interval] & MAE & RMSE & Intercept & Slope & Split\\\midrule
MaxCut 2 & $H$ & $5.28$ & $5.97$ & $-0.69\, [-2.91, 1.47]$ & $7.95$ & $15.17$ & $4.33$ & $0.31$ & $2.01$\\
 & $H'$ & $1.35$ & $-0.95$ & $2.31\, [1.51, 3.21]$ & $3.01$ & $10.30$ & $-0.70$ & $-0.19$ & $1.71$\\
 & B3 & $0.33$ & $0.11$ & $0.21\, [-0.05, 0.47]$ & $0.67$ & $2.72$ & $0.07$ & $0.13$ & $0.47$\\
 & Alt. & $-172.40$ & $-174.97$ & $2.57\, [-2.98, 7.71]$ & $37.35$ & $71.15$ & $-5.29$ & $0.98$ & $13.25$\\
\midrule
Ising 1 & $H$ & $0.85$ & $0.39$ & $0.46\, [0.32, 0.60]$ & $1.22$ & $1.78$ & $-0.15$ & $0.64$ & $1.91$\\
 & $H'$ & $0.79$ & $0.33$ & $0.46\, [0.32, 0.60]$ & $1.21$ & $1.77$ & $0.25$ & $0.10$ & $1.92$\\
 & B3 & $0.02$ & $-0.09$ & $0.11\, [0.04, 0.20]$ & $0.17$ & $0.73$ & $-0.01$ & $-4.57$ & $0.17$\\
 & Alt. & $-6.86$ & $-7.29$ & $0.43\, [0.00, 0.87]$ & $2.03$ & $2.93$ & $-0.90$ & $0.93$ & $1.82$\\
\midrule
Ising 2 & $H$ & $5.64$ & $4.19$ & $1.45\, [0.78, 2.13]$ & $3.03$ & $4.93$ & $-0.34$ & $0.80$ & $2.81$\\
 & $H'$ & $1.64$ & $0.92$ & $0.72\, [0.43, 1.01]$ & $1.99$ & $3.07$ & $-0.18$ & $0.67$ & $2.78$\\
 & B3 & $0.03$ & $0.04$ & $-0.01\, [-0.07, 0.04]$ & $0.12$ & $0.93$ & $0.01$ & $1.19$ & $0.17$\\
 & Alt. & $-9.61$ & $-8.93$ & $-0.68\, [-1.26, -0.09]$ & $3.29$ & $4.81$ & $-0.25$ & $0.90$ & $2.13$\\
\midrule
XXZ & $H$ & $3.27$ & $5.04$ & $-1.77\, [-2.50, -1.08]$ & $5.50$ & $8.31$ & $0.21$ & $1.48$ & $1.20$\\
 & $H'$ & $1.11$ & $-2.88$ & $3.99\, [3.34, 4.67]$ & $4.11$ & $7.76$ & $-2.20$ & $-0.61$ & $0.95$\\
 & B3 & $13.07$ & $-0.69$ & $13.76\, [8.01, 20.22]$ & $13.76$ & $51.70$ & $-0.20$ & $-0.04$ & $0.33$\\
 & Alt. & $-113.88$ & $-20.37$ & $-93.51\, [-96.46, -90.34]$ & $97.09$ & $159.90$ & $2.31$ & $0.20$ & $8.77$\\
\bottomrule\end{tabular}
\end{table*}
\begin{table*}[!tbp]
\centering\scriptsize
\setlength{\tabcolsep}{2.8pt}
\caption{All alternatives specified independently of the winner of $F$. Mean absolute error of three forecasts and paired differences in that error. The final column compares the mean application losses of the two feature controls. Values are multiplied by $10^3$ with descriptive pointwise 95\% root intervals.}
\label{tab:r6alt}
\begin{tabular}{@{}lrrrrrr@{}}\toprule
Panel & Zero & Train & RF & RF minus zero & RF minus train & Masked minus full\\\midrule
MaxCut 2 & $175.83$ & $172.15$ & $37.35$ & $-138.48\, [-149.13, -126.66]$ & $-134.80\, [-147.01, -121.36]$ & $5.94\, [2.26, 10.44]$\\
Ising 1 & $7.41$ & $34.30$ & $2.03$ & $-5.39\, [-5.79, -5.00]$ & $-32.28\, [-32.74, -31.80]$ & $0.02\, [-0.10, 0.14]$\\
Ising 2 & $10.10$ & $32.66$ & $3.29$ & $-6.81\, [-8.00, -5.56]$ & $-29.37\, [-30.25, -28.44]$ & $0.01\, [-0.13, 0.15]$\\
XXZ & $21.79$ & $42.80$ & $97.09$ & $75.30\, [70.51, 79.72]$ & $54.29\, [49.60, 58.63]$ & $-1.90\, [-2.51, -1.33]$\\
\bottomrule\end{tabular}
\end{table*}

\paragraph{Feature controls.}
The full auxiliary forest reproduces $F$. Both forests used the same training roots, four grouped folds, targets, weights, seeds and hyperparameters. The ablation removed 40 of 272 predictors, including angle and observable descriptors, tolerance variables, selected estimates of native CX counts and modeled time, and the physical proxy. Circuit structure, broad family indicators and some resource descriptors, including planned entanglement packets, remained available. Ising and XXZ share the same variational energy indicator. The last column of Table~\ref{tab:r6alt} cannot isolate the effect of angles or observables alone.

\paragraph{Execution sensitivity.}
We use the first 12 roots per available stratum under good link with both budgets and recipes. Reducing only DIRECT CX error from .020 to .004 retains linear topology. We rebuild menus and reselect plans. Separately we allocate residual Bell error to $X$, $Z$ or $XZ$ on the second half, holding information, menus and choices fixed and reusing nominal DIRECT/CUT outcomes (Table~\ref{tab:r6stress}). Table~\ref{tab:r6work} distinguishes stopped trials from missing estimates. Equal participations leave time and link work free to vary.
\begin{table*}[!tbp]
\centering\scriptsize
\setlength{\tabcolsep}{3.1pt}
\caption{Good-link sensitivity on the first 12 roots per stratum, two recipes per budget. Loss contrasts are multiplied by $10^3$. Changes are improved DIRECT minus nominal. Switch counts $F$ mode changes among 24 states. Time is the mean change in reached duration per $F$ estimate. The last three columns replace only the residual Bell error and retain the nominal choices.}
\label{tab:r6stress}
\begin{tabular}{@{}llrrrrrrrrr@{}}\toprule
Stratum & $P$ & Base $D$ & $\Delta D$ & $\Delta G$ & $\Delta B$ & Switch & $\Delta t$ (ms) & $D_X$ & $D_Z$ & $D_{XZ}$\\\midrule
MaxCut 2 & Low & $-0.773$ & $2.088$ & $-1.019$ & $0.000$ & $0$ & $-37.05$ & $-0.360$ & $-0.020$ & $-0.134$\\
 & High & $4.965$ & $-3.238$ & $-5.869$ & $0.000$ & $0$ & $-83.69$ & $5.099$ & $4.913$ & $5.070$\\
Ising 1 & Low & $0.401$ & $-0.005$ & $-0.005$ & $0.100$ & $0$ & $0.00$ & $0.301$ & $-0.009$ & $0.233$\\
 & High & $0.237$ & $0.082$ & $0.082$ & $0.000$ & $0$ & $2.68$ & $0.237$ & $0.237$ & $0.237$\\
Ising 2 & Low & $-0.627$ & $0.360$ & $-2.524$ & $0.000$ & $0$ & $0.00$ & $-0.662$ & $-0.704$ & $-0.593$\\
 & High & $0.495$ & $-0.205$ & $-2.081$ & $0.000$ & $0$ & $0.00$ & $0.506$ & $0.613$ & $0.546$\\
XXZ 1 & Low & $-0.448$ & $-0.646$ & $-5.114$ & $1.191$ & $8$ & $-5.40$ & $-0.310$ & $-0.428$ & $-0.150$\\
 & High & $-0.431$ & $-0.771$ & $-5.278$ & $0.701$ & $8$ & $-86.32$ & $-0.417$ & $-0.588$ & $-0.435$\\
XXZ 2 & Low & $-1.566$ & $-1.424$ & $-11.031$ & $1.714$ & $8$ & $-38.46$ & $-1.834$ & $-1.754$ & $-2.107$\\
 & High & $-1.976$ & $-1.261$ & $-10.903$ & $1.529$ & $8$ & $-615.19$ & $-2.128$ & $-1.831$ & $-1.974$\\
\bottomrule\end{tabular}
\end{table*}
\begin{table*}[!tb]
\centering\small\setlength{\tabcolsep}{6pt}
\captionsetup{font=small}
\renewcommand{\arraystretch}{1.3}
\caption{XXZ-128 work per requested estimate. Each depth and budget has
2,048 estimates per rule, including four returns per state. Time is
modeled execution time reached, including unsuccessful attempts.
CX, issued attempts, delivered pairs and surviving trials are in thousands.
Stops count trials reaching the retry cap. Failures count missing complete
estimates. The lower panel gives paired differences with descriptive
pointwise 95\% intervals over all 128 roots, weighting depths equally.}
\label{tab:r6work}
\begin{tabular}{@{}llrrrrrrrrr@{}}\toprule
$P$ & Depth & Rule & Loss $\times10^3$ & Time (s) & CX & Attempts & Pairs & Survivors & Stops & Failures\\\midrule
$16{,}384$ & 1 & $H$ & 16.509 & 0.923 & 442.50 & 80.65 & 73.73 & 10.24 & 0.0059 & 0\\
 &  & $H^\prime$ & 8.792 & 0.398 & 301.19 & 20.16 & 18.43 & 10.24 & 0.0024 & 0\\
 &  & $F$ & 12.230 & 0.592 & 345.41 & 46.78 & 42.11 & 8.93 & 0.0059 & 0\\
 &  & B3 & 11.268 & 0.559 & 367.33 & 38.82 & 34.94 & 11.17 & 0.0054 & 0\\
\midrule
 & 2 & $H$ & 18.769 & 1.751 & 882.63 & 161.30 & 147.46 & 10.24 & 0.0132 & 0\\
 &  & $H^\prime$ & 10.741 & 0.700 & 593.86 & 40.33 & 36.86 & 10.24 & 0.0034 & 0\\
 &  & $F$ & 13.338 & 0.971 & 526.08 & 82.94 & 75.52 & 8.19 & 0.0044 & 0\\
 &  & B3 & 13.338 & 0.971 & 526.08 & 82.94 & 75.52 & 8.19 & 0.0044 & 0\\
\midrule
$262{,}144$ & 1 & $H$ & 16.392 & 14.764 & 7079.96 & 1290.44 & 1179.65 & 163.84 & 0.0884 & 0\\
 &  & $H^\prime$ & 8.652 & 6.369 & 4818.97 & 322.60 & 294.91 & 163.84 & 0.0317 & 0\\
 &  & $F$ & 11.837 & 8.745 & 5204.10 & 687.61 & 615.94 & 142.85 & 0.0630 & 0\\
 &  & B3 & 10.030 & 7.916 & 5467.26 & 524.81 & 470.02 & 183.81 & 0.0532 & 0\\
\midrule
 & 2 & $H$ & 18.765 & 28.008 & 14122.01 & 2580.87 & 2359.29 & 163.84 & 0.2012 & 0\\
 &  & $H^\prime$ & 10.571 & 11.195 & 9501.73 & 645.21 & 589.82 & 163.84 & 0.0557 & 0\\
 &  & $F$ & 12.877 & 14.223 & 8296.44 & 1199.21 & 1087.49 & 131.07 & 0.0933 & 0\\
 &  & B3 & 12.877 & 14.223 & 8296.44 & 1199.21 & 1087.49 & 131.07 & 0.0933 & 0\\
\bottomrule\end{tabular}
\par\medskip
\begin{tabular}{@{}llrrr@{}}\toprule
$P$ & Change & Time (s) & CX (thousands) & Attempts (thousands)\\\midrule
$16{,}384$ & $H^\prime-F$ & $-0.233\,[-0.256, -0.209]$ & $11.78\,[7.38, 16.27]$ & $-34.62\,[-37.61, -31.54]$\\
 & $H^\prime-\mathrm{B3}$ & $-0.216\,[-0.243, -0.189]$ & $0.81\,[-7.24, 9.13]$ & $-30.63\,[-33.77, -27.41]$\\
$262{,}144$ & $H^\prime-F$ & $-2.702\,[-2.973, -2.424]$ & $410.08\,[366.55, 453.46]$ & $-459.50\,[-499.01, -418.86]$\\
 & $H^\prime-\mathrm{B3}$ & $-2.287\,[-2.634, -1.932]$ & $278.50\,[174.47, 385.53]$ & $-378.10\,[-421.99, -333.12]$\\
\bottomrule\end{tabular}
\end{table*}

\begin{table*}[!tb]
\centering\small\setlength{\tabcolsep}{6pt}
\captionsetup{font=small}
\renewcommand{\arraystretch}{1.3}
\caption{Between-panel diagnostic at 16,384 participations. Means and new minus old differences use $10^3$ times normalized loss. Ratios divide the new mean by the old. The first three intervals share a post hoc family ($K=3$). The last two are descriptive ($K=1$) for changes in within-panel paired contrasts. Each depth contributes half of each mean.}
\label{tab:r61shift}
\begin{tabular}{@{}lrrrr@{}}\toprule
Rule or contrast & XXZ-96 & XXZ-128 & Ratio & Difference [interval]\\\midrule
$H$ & 13.569 & 17.639 & 1.300 & $\phantom{-}4.070\,[0.286, 7.875]$\\
$F$ & 9.891 & 12.784 & 1.293 & $\phantom{-}2.894\,[0.285, 5.543]$\\
B3 & 9.496 & 12.303 & 1.296 & $\phantom{-}2.807\,[0.362, 5.290]$\\
\midrule
$G=H-F$ & 3.678 & 4.855 & -- & $\phantom{-}1.176\,[-0.131, 2.465]$\\
$B=\mathrm{B3}-F$ & -0.394 & -0.481 & -- & $\phantom{-}-0.087\,[-0.465, 0.308]$\\
\bottomrule\end{tabular}
\end{table*}

\paragraph{Resource attribution.}
Each rule incurs its action's work once per state and repeat, including work before stops. We report totals for $F$ and per-request values for all four rules across five strata. DIRECT and CUT use no link attempts.

\paragraph{Comparing XXZ panels.}
No chain recurs up to reflection. We checked draws, 96 historical input circuits, profiles, models and weights. At the common budget, mean loss rose for $H$, $F$ and B3 in all eight depth--profile cells. Mean scales were 40.629 and 40.558. Absolute ideal energy correlated with unscaled absolute error. In the two panels $|\mu_r^\star|/s_r$ averaged .05004 and .06370, with correlations .834 and .846 with the loss of $F$. Neither panel required clipping. An exploratory post hoc decomposition split $L$ into net magnitude decrease $(|\mu_r^\star|-|\widetilde\mu|)/s_r$ and a nonnegative remainder. The former rose by .004140, .002973 and .002823 for $H$, $F$ and B3. Remainders fell slightly. These shifts reveal no physical cause.

\paragraph{Checking the simulator on old plans.}
We took the first eight identifiers at each depth in a fixed hash order, before examining their losses for this check. The 128 states supplied 249 distinct actions across $H$, $F$ and B3 (41 CUT, 208 REMOTE). Decoding 996 archived returns agreed within $10^{-12}$ in normalized loss. On the same physical plans the largest setting-level total variation diagnostic was below $5\times10^{-14}$. With four new independent returns per action, mean changes were $.000031$, $.000007$ and $.000050$ (conditional Monte Carlo standard errors $.000116$, $.000112$, $.000119$). These checks constrain drift on the selected inputs. They do not establish equivalence across populations.

\paragraph{Identity under recompilation.}
Stored predictors reproduced all 384 choices. Recompilation preserved each menu's feature and forest score multisets and every selected mode but changed serialized IDs. Depth-one CUT ties changed the B3 winner in six states and $F$ in two of those six. $H$ never changed. The simulator check uses archived actions and cannot exclude tie effects elsewhere.

\end{document}